\documentclass[
  aps,
  prl,
  reprint,
  superscriptaddress,
  amsmath,
  amssymb,
  longbibliography
]{revtex4-2}

\usepackage{graphicx}
\usepackage{placeins}
\usepackage{xcolor}
\usepackage{braket}
\usepackage[colorlinks=true,linkcolor=blue,citecolor=blue,urlcolor=blue]{hyperref}

\makeatletter
\renewcommand{\figurename}{Fig.}
\renewcommand{\tablename}{Table}
\renewcommand{\thetable}{\arabic{table}}
\makeatother

\graphicspath{{figures/}}

\newcommand{\Er}{\mathrm{Er}}
\newcommand{\Erion}{\mathrm{Er}^{3+}}
\newcommand{\ErO}{\mathrm{Er}_2\mathrm{O}_3}
\newcommand{\Cthreei}{C_{3i}}
\newcommand{\Ctwo}{C_2}
\newcommand{\snote}[2]{%
  \refstepcounter{section}%
  \subsection*{\thesection\quad #1}\label{#2}}
  
\newcounter{ssub}[section]

\newcommand{\ssub}[2]{%
  \refstepcounter{ssub}%
  \subsubsection*{\arabic{section}.\arabic{ssub}\quad #1}\label{#2}}

\begin{document}

\title{A hybrid magnon–optical quantum system in a stoichiometric erbium antiferromagnet}

\author{Matt Shmukler}
\affiliation{Department of Physics, University of Chicago}

\author{Mulundano Machiya}
\affiliation{Pritzker School of Molecular Engineering, University of Chicago}

\author{Bartek Fecko}
\affiliation{Department of Physics, University of Chicago}
\affiliation{Pritzker School of Molecular Engineering, University of Chicago}

\author{Haitao Zhang}
\affiliation{Corning Research and Development Corporation}

\author{Tian Zhong}
\email{tzh@uchicago.edu}
\affiliation{Pritzker School of Molecular Engineering, University of Chicago}


\begin{abstract}
An ideal quantum system would combine strong interactions among its constituents with long-lived coherence. In practice, solid-state emitters follow the opposite design rule: dilution into non-magnetic hosts isolates them from decohering interactions at the expense of collective response. Here we defy this rule and realize a hybrid quantum system in which coherent optical emitters and magnons of the same atomic species coexist and couple within a single lattice. Our testbed is stoichiometric \(\ErO\), a fully concentrated antiferromagnet whose erbium ions are both optical emitters and part of the magnetic order. The ions retain telecom-wavelength optical transitions with sub-gigahertz inhomogeneous linewidths and homogeneous linewidths down to \(10.9(1)~\mathrm{kHz}\). A magnon-assisted optical sideband couples these transitions to the lattice's own magnons. Tuning the magnon spectrum with a magnetic field switches the optical coherence off and on, and its temperature dependence tracks the same magnon energies. Near defects, clock-like optical transitions with a zero-field avoided crossing show the longest coherence. Magnons thus control optical coherence, and defects in the stoichiometric lattice host a new type of zero-field clock state. Our results open a vast new class of stoichiometric rare-earth magnets as hybrid magnon--optical systems for quantum transduction, memory and networking.
\end{abstract}
\maketitle


Collective order and quantum coherence are usually at odds. Collective excitations such as magnons emerge from dense ensembles of strongly interacting spins, whereas long-lived localized states are obtained by isolating individual spins or atoms from their environment. In magnets, the interactions that generate order and magnons also produce the fluctuations that govern local coherence. Realizing a system that hosts both, with localized quantum states embedded in and coupled to a collectively ordered medium, would open new opportunities for quantum devices and functionalities.

Rare-earth ions in solids provide a rich setting for combined optical and spin quantum degrees of freedom. Their shielded \(4f\) states support narrow optical transitions and long coherence times~\cite{thiel_rare-earth-doped_2011,zhong_emerging_2019}, and Kramers ions add microwave-addressable electronic spins~\cite{gupta_robust_2023}. These properties underpin quantum memories~\cite{zhong_nanophotonic_2017,zhong_optically_2015,rancic_coherence_2018}, sensing~\cite{degen_quantum_2017}, quantum networking~\cite{kimble_quantum_2008}, and microwave-to-optical transduction~\cite{williamson_magneto-optic_2014,xie_scalable_2024}. Erbium is especially attractive because its optical transitions lie in the low-loss telecom C band~\cite{bottger_optical_2006,gupta_dual_2025}. Nearly all of this body of work follows a dilution rule: the ions are doped sparsely into non-magnetic hosts~\cite{thiel_rare-earth-doped_2011,zhong_emerging_2019,fukumori_subkilohertz_2020}, which suppresses ion--ion interactions and magnetic fluctuations at the cost of collective response.

Stoichiometric rare-earth crystals reach the opposite limit. The optically active ion is a lattice constituent rather than a dilute impurity, giving maximal density without doping disorder. Non-Kramers stoichiometric compounds can show remarkably narrow optical lines~\cite{pearson_narrow_2025,shelby_frequency-dependent_1980,serrano_ultra-narrow_2022}, most notably isotopically purified \(\mathrm{EuCl}_3\cdot 6\mathrm{H_2O}\)~\cite{ahlefeldt_ultranarrow_2016,ahlefeldt_optical_2013}, but their electronic states carry negligible magnetic moment. Kramers ions carry large moments, and their stoichiometric compounds tend to order magnetically. Erbium alone forms many such magnets, with ordering temperatures below a few kelvin~\cite{berrington_optical_nodate}, as do other Kramers ions~\cite{moon_magnetic_1968}. In the Kramers magnet \(\mathrm{^7LiErF_4}\), inhomogeneous linewidths as narrow as \(250~\mathrm{MHz}\) show that magnetic order can suppress broadening~\cite{berrington_negative_2023,berrington_optical_nodate}. However, the optical coherence of such magnets, and its relation to their collective excitations, remain unexplored.

\begin{figure*}[t]
\centering
\includegraphics[width=\textwidth]{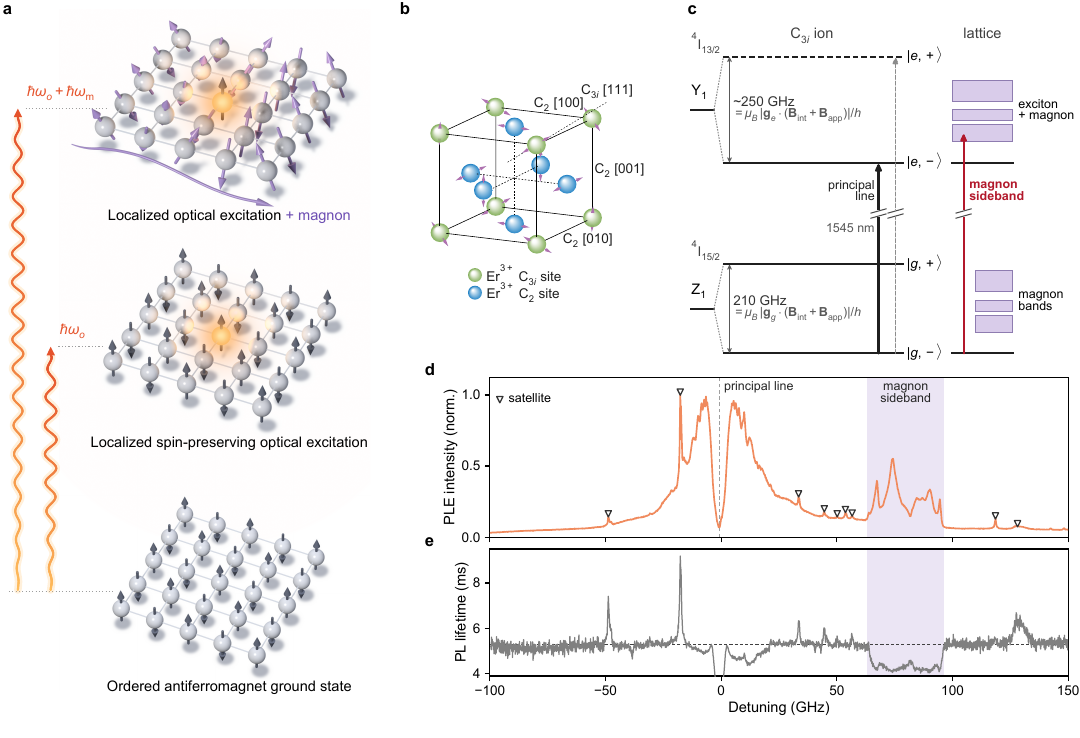}
\caption{\textbf{Localized optical excitations in a collective magnet.}
\textbf{a},~Concept (schematic). In an antiferromagnet whose magnetic ions are also optical emitters, a photon at \(\hbar\omega_o\) creates a localized optical excitation that preserves the ground-state spin (middle). A photon at \(\hbar\omega_o+\hbar\omega_m\) creates the same excitation together with a magnon (top).
\textbf{b},~Magnetic structure of \(\ErO\) (oxygen omitted), showing the \(\Ctwo\) and \(\Cthreei\) erbium sites and their local symmetry axes. Arrows indicate the ordered moments below \(T_N\)~\cite{moon_magnetic_1968}.
\textbf{c},~Level scheme of a \(\Cthreei\) ion (not to scale). Left: the internal field \(\mathrm{\textbf{B}_{int}}\), plus any applied field \(\mathrm{\textbf{B}_{app}}\), splits the \(\mathrm{Z_1}\) and \(\mathrm{Y_1}\) doublets into \(\ket{g,\pm}\) and \(\ket{e,\pm}\). Quoted splittings are zero-field values. The principal line is the spin-preserving transition \(\ket{g,-}\rightarrow\ket{e,-}\) (black arrow). The spin-flip transition to \(\ket{e,+}\) (gray dashed arrow) is too weak to observe, and the dashed level marks its estimated position. Right: in the ordered lattice, spin excitations form magnon bands. The magnon sideband (red arrow) is an optical excitation accompanied by magnon creation, ending in the exciton + magnon continuum.
\textbf{d},~Zero-field photoluminescence-excitation (PLE) spectrum, showing the principal \(\Cthreei\) line (dashed), narrow satellites (triangles) and the blue-detuned magnon sideband (shaded in \textbf{d},\textbf{e}).
\textbf{e},~Photoluminescence lifetime versus excitation frequency. The dashed line marks \(5.3~\mathrm{ms}\). Within a few gigahertz of the line center, reabsorption suppresses the PLE signal in \textbf{d} and makes the fitted lifetime in \textbf{e} unreliable. Detuning is measured from \(194~\mathrm{THz}\) here and in all subsequent figures.}
\label{fig:ple_lifetime}
\end{figure*}

A complementary approach pairs a magnetically ordered host with a separate, dilute optical species~\cite{hiraishi_long_2025,trainor_elucidating_2026}. Antiferromagnetic \(\mathrm{GdVO_4}\) supports narrow magnon resonances ultrastrongly coupled to microwave cavities~\cite{everts_ultrastrong_2020}, and \(\Erion\) dopants in this host show long optical coherence and strong coupling to the \(\mathrm{Gd}\) magnons~\cite{hiraishi_long_2025}. Optical coherence and collective magnetic excitations can therefore coexist and couple, but the two roles remain split between species. In a stoichiometric Kramers magnet, every optically active ion is part of the magnetic order, so the emitters' own magnetic phase becomes a handle on their optical coherence (Fig.~\ref{fig:ple_lifetime}a).

Here, we realize this regime in stoichiometric \(\ErO\), a crystal in which every cation is an optical emitter and every emitter is part of an antiferromagnet. Its telecom C-band transitions, N\'eel temperature of \(T_N = 3.4~\mathrm{K}\), and oxygen lattice nearly free of nuclear spins make it a natural testbed. Despite an extreme density, the erbium ions retain sub-gigahertz inhomogeneous linewidths and homogeneous linewidths down to \(10.9(1)~\mathrm{kHz}\). They also couple to the magnons of their own lattice through a magnon-assisted optical sideband. Tuning the magnon spectrum with a magnetic field switches the optical coherence off and on, and its temperature dependence tracks the same magnon energies. Near defects, the lattice also hosts erbium centers with clock-like transitions and the longest coherence times we observe. Magnetic order thus becomes a tunable resource for controlling coherence. \(\ErO\) is a first testbed in a vast, largely unexplored family of stoichiometric rare-earth magnets spanning many ions, lattices and magnetic ground states. Exploring this family could yield single integrated quantum systems in which magnons mediate microwave-to-optical transduction, localized ions store optical quantum states, and ion–ion interactions enable quantum processing.

\section*{Optical emitters inside an antiferromagnet}

\(\ErO\) contains two crystallographically distinct erbium sites, with \(\Ctwo\) and \(\Cthreei\) symmetry in a 3:1 ratio (Fig.~\ref{fig:ple_lifetime}b). Our sample is polycrystalline (Methods) with micron-scale grains of random orientations. As we show below, all the essential physics is visible despite the averaging over grains. We focus on the centrosymmetric \(\Cthreei\) site, whose lowest $^4I_{15/2}(Z_1)\rightarrow{}^4I_{13/2}(Y_1)$ optical transition lies near \(1545.3~\mathrm{nm}\). Below the N\'eel temperature of \(3.4~\mathrm{K}\), the \(\Cthreei\) magnetic moments order along their local \(\langle111\rangle\) axes~\cite{moon_magnetic_1968}, and the resulting internal field of about \(1~\mathrm{T}\), predominantly dipolar~\cite{moon_magnetic_1968,dean_spectroscopy_1972}, splits each Kramers doublet at zero applied field  (Fig.~\ref{fig:ple_lifetime}c). The ground-state splitting is \(\approx210~\mathrm{GHz}\)~\cite{dean_spectroscopy_1972}, and we estimate the excited-state splitting at \(\approx250~\mathrm{GHz}\) (Supplementary Information~\ref{si:ysplit-neel}). At millikelvin temperatures, only \(\ket{g,-}\) is thermally occupied. Inversion symmetry forbids forced electric-dipole transitions at the \(\Cthreei\) site, so magnetic-dipole transitions dominate the optical response~\cite{bottger_optical_2025,dean_spectroscopy_1972}. The spin-flipping transition \(\ket{g,-}\rightarrow{}\ket{e,+}\) is symmetry-allowed but too weak to observe~\cite{reinemer_optical_2003,gupta_dual_2025}, so the spectrum is dominated by the spin-preserving transition \(\ket{g,-}\rightarrow{}\ket{e,-}\), which we call the principal line.

The zero-field photoluminescence-excitation (PLE) spectrum (Fig.~\ref{fig:ple_lifetime}d) shows the principal \(\Cthreei\) line, several narrow satellite features, and a broad sideband approximately \(60\) to \(95~\mathrm{GHz}\) blue-detuned from the principal line. The principal line is inhomogeneously broadened by the strain and electric fields of defects, impurities, and grain boundaries. Distant defects produce a continuous distribution of small shifts that forms the line and its wings~\cite{ahlefeldt_method_2013,guo_towards_2026}. Defects close to an ion instead produce larger, discrete shifts that appear as narrow satellites, as is commonly observed in concentrated rare-earth systems~\cite{reinemer_optical_2003,ahlefeldt_method_2013,cone_optical_1993,hiraishi_optical_2026}. The narrow inhomogeneous linewidth allows individual local configurations to be resolved~\cite{ahlefeldt_ligand_2009}. Each satellite's integrated absorption corresponds to at most $\sim\!10^{-4}$ of the $\Cthreei$ ions, as expected for ions near dilute defects. At the line center, the large optical depth suppresses the PLE signal through reabsorption and modifies photoluminescence through radiation trapping.

In reflection, the laser is focused through the sample onto a mirror, so the signal is dominated by double-pass transmission (Methods, Fig.~\ref{fig:ed_1}). We fit the reflection and transmission spectra (Extended Data Fig.~\ref{fig:ed_2}a,b) jointly with a model~\cite{berrington_optical_nodate} of the sample's resonant magnetic-dipole response, including its interference fringes (Supplementary Information~\ref{si:model}). The line center is opaque, with an estimated peak absorption of \(\approx 2.5\times10^4~\mathrm{cm^{-1}}\). The fit is constrained by the dispersion-induced chirp of the fringes, which fixes the oscillator strength of the principal line \(f=4.0\times10^{-8}\), and by the absorption wings, which correspond to a Lorentzian width of \(460~\mathrm{MHz}\) (Supplementary Information~\ref{si:model}). The opaque center does not constrain an additional Gaussian contribution. The satellites are not opaque, and their inhomogeneous linewidths of \(260 ~\mathrm{to}~670~\mathrm{MHz}\) (Extended Data Table~\ref{edtab:satellites}) confirm sub-gigahertz inhomogeneous broadening despite full Kramers-ion concentration and the polycrystalline form of the sample, compared with \(250~\mathrm{MHz}\) in single-crystal \(\mathrm{^7LiErF_4}\)~\cite{berrington_negative_2023}. 

Away from the strongly absorbing line center, the photoluminescence lifetime (Fig.~\ref{fig:ple_lifetime}e) is \(5.3~\mathrm{ms}\) (Fig.~\ref{fig:ed_3}), in agreement with the magnetic-dipole radiative rate for the measured group index of 2.54 (Extended Data Fig.~\ref{fig:ed_2}c, Supplementary Information~\ref{si:index}). This lifetime is noticeably shortened from dilute erbium emitters in Y$_2$O$_3$ (14.6 ms) with $n_\mathrm{Y_2O_3}=1.89$. The lifetime is enhanced on several satellites and suppressed within the sideband, indicating that the excitation of the latter accesses an additional relaxation channel.

\section*{Magnon-assisted optical transitions}
\begin{figure*}[t]
\centering
\includegraphics[width=\textwidth]{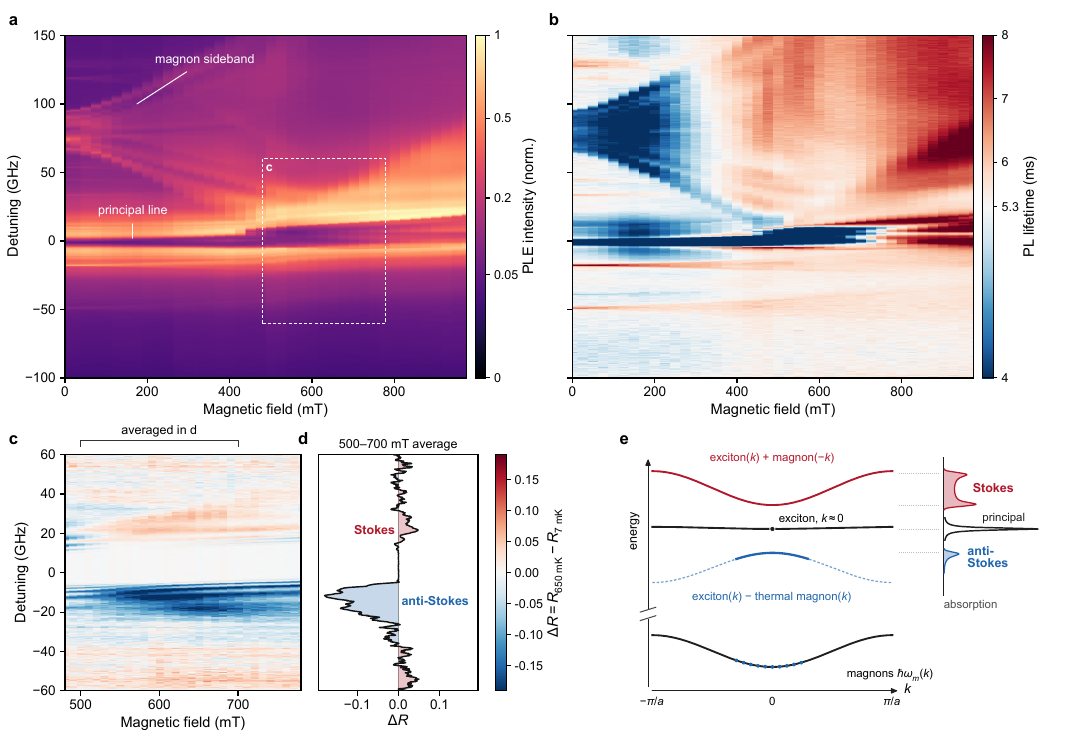}
\caption{\textbf{Magnon-assisted optical transitions.}
\textbf{a},~PLE intensity versus applied magnetic field and detuning (nonlinear color scale). The magnon sideband splits into several field-dependent branches. The dashed box marks the region shown in \textbf{c}.
\textbf{b},~Photoluminescence lifetime over the same range. The color scale is centered on the off-resonant lifetime of \(5.3~\mathrm{ms}\) (white), so blue marks a shortened lifetime.
\textbf{c},~Differential reflection \(\Delta R = R(650~\mathrm{mK}) - R(7~\mathrm{mK})\), with both spectra normalized. Negative \(\Delta R\) (blue) indicates absorption added on heating. Narrow horizontal stripes are temperature-dependent etalon fringes.
\textbf{d},~\(\Delta R\) averaged over 500--700~mT. Heating adds absorption below the principal line (anti-Stokes) and slightly reduces it in the sideband above (Stokes), as expected for magnon-assisted processes.
\textbf{e},~Schematic of magnon-assisted absorption (band shapes illustrative). Left: dispersions of magnons (bottom) and optical excitations (top). Light at \(k\approx 0\) excites the nearly flat exciton band, giving the principal line. In the Stokes process, light creates an exciton and a magnon with opposite momenta, so absorption spans the exciton + magnon continuum (red). In the anti-Stokes process, absorption annihilates a thermally populated magnon (blue), which is possible only at elevated temperature. Right: the resulting absorption spectrum.}
\label{fig:fielddep}
\end{figure*}
An applied magnetic field strongly modifies the sideband, in contrast to the weak field dependence of the principal line and the satellites, as expected for spin-preserving transitions (Supplementary Information~\ref{si:ysplit-summary}). In PLE (Fig.~\ref{fig:fielddep}a), the sideband separates into multiple branches, and the photoluminescence lifetime (Fig.~\ref{fig:fielddep}b) is suppressed throughout the sideband, tracking its spectral structure. The sideband absorbs only weakly (Extended Data Fig.~\ref{fig:ed_2}b), so the suppression is not a reabsorption artifact.  

We identify this feature as a magnon sideband, the standard picture in insulating antiferromagnets and previously reported in the far-infrared spectrum of \(\ErO\)~\cite{dean_spectroscopy_1972}, in which an optical excitation is accompanied by the creation of a magnon~\cite{sell_review_1968,greene_observation_1965,loudon_theory_1968} (Fig.~\ref{fig:fielddep}e). The \(4\mathrm{f}\) excitation is a Frenkel exciton localized on a single \(\Cthreei\) ion. It can move only to other \(\Cthreei\) ions, because the \(\Ctwo\) transitions lie more than a terahertz away. This transfer is weak, so the exciton band is nearly flat compared with the magnon dispersion. Because the incident optical photon carries negligible crystal momentum, the exciton and magnon carry opposite momenta, and the optical spectrum samples a continuum of exciton--magnon final states set by the magnon dispersion. The sideband spans \(\sim\!35~\mathrm{GHz}\) and contains multiple features of gigahertz width, as expected for band-edge singularities of a multi-branch magnon spectrum rather than a localized spin flip (Supplementary Information~\ref{si:ysplit-twoion}). A single-ion transition would instead produce a single line, since all \(\Cthreei\) ions are equivalent at zero field, and the \(\Cthreei\) spin flips lie far above the sideband. A spin-wave model of the ordered state (Methods, Supplementary Information~\ref{si:spinwave}), building on Refs.~\cite{berrington_optical_nodate,maleki_crystal_2025}, gives a sideband of this form. For exchange interactions consistent with the zero-field sideband, the \(\Cthreei\) splitting, and the magnetic structure, the model can also reproduce how the spectrum splits and how its low-frequency edge (which we call the onset) softens with field (Extended Data Fig.~\ref{fig:ed_mag}).

Figure~\ref{fig:fielddep}c shows the change in the normalized reflection spectrum upon heating the mixing chamber from \(7~\mathrm{mK}\) to \(650~\mathrm{mK}\). At \(500\)--\(700~\mathrm{mT}\), where the sideband branches approach the principal line, heating adds spectral weight on the low-frequency side of the line and slightly reduces the high-frequency sideband (Fig.~\ref{fig:fielddep}d). These changes are distinguished from etalon fringes by their broad spectral structure and field dependence, and are also visible in the raw spectra (Fig.~\ref{fig:ed_4}). 

This mirrored response is characteristic of Stokes and anti-Stokes magnon-assisted optical processes (Fig.~\ref{fig:fielddep}e). At \(7~\mathrm{mK}\) only magnon creation contributes to the sideband, whereas at elevated temperature an optical excitation can also annihilate a thermally populated magnon. The anti-Stokes signal is resolved at \(500\)--\(700~\mathrm{mT}\) because the lowest magnon branches there lie only \(\approx15\)--\(20~\mathrm{GHz}\) above the ground state, giving a thermal occupation of \(\approx0.4\) at \(650~\mathrm{mK}\), compared with \(\lesssim0.03\) for the \(\gtrsim~50~\mathrm{GHz}\) magnons that form the sideband at zero field. On the Stokes side, thermal redistribution of population competes with the Bose enhancement of magnon creation, so the Stokes weight need not increase on heating, and the two responses need not be symmetric. The thermal response, field dependence, and width of the sideband together identify it as a magnon-assisted optical transition, which couples localized erbium excitations to the magnons of the same lattice.
\section*{Magnon-controlled optical coherence}

\begin{figure*}[t]
\centering
\includegraphics[width=0.9\textwidth]{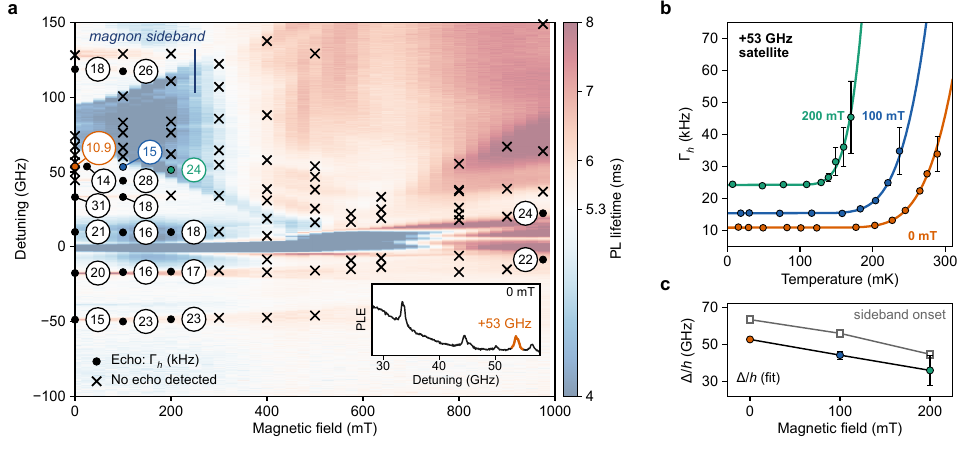}
\caption{\textbf{Magnon-controlled optical coherence.}
\textbf{a},~Homogeneous linewidths \(\Gamma_h\) from two-pulse photon echoes (circled values, in kHz), overlaid on the photoluminescence lifetime map of Fig.~\ref{fig:fielddep}b. Crosses mark positions with no measurable echo, where the echo decayed within a few pulse separations of the shortest usable separation (\(\approx 3.6~\mu\mathrm{s}\); Supplementary Information~\ref{si:echoes-analysis}). The narrowest linewidth, on the \(+53~\mathrm{GHz}\) satellite at zero field, is highlighted in orange (inset: zero-field PLE around this satellite). The same satellite at 100 and 200~mT is marked in the colors used in \textbf{b}.
\textbf{b},~Temperature dependence of \(\Gamma_h\) for the \(+53~\mathrm{GHz}\) satellite at 0, 100 and 200~mT, with fits to equation~(\ref{eq:temp_fit}). Temperatures are measured at the mixing chamber.
\textbf{c},~Activation energy \(\Delta/h\) from the fits in \textbf{b} (filled circles) and the sideband onset (open squares) versus magnetic field. The onset is defined as where the photoluminescence lifetime begins to drop in Fig.~\ref{fig:fielddep}b (Methods). Lines are guides to the eye. Error bars are \(1\sigma\) fit uncertainties, except for the onset, where they are half the width of the lifetime edge.}
\label{fig:coherence}
\end{figure*}

We probe the optical coherence using two-pulse photon echoes. The echo amplitude decays are non-exponential and are well described by $\exp[-(2\tau/T_M)^x]$ with $x\approx1.5$--$3$, consistent with spectral diffusion~\cite{mims_phase_1968,bottger_optical_2006}, and we report the effective homogeneous linewidth $\Gamma_h=1/(\pi T_M)$ (Methods, Supplementary Information~\ref{si:echoes-analysis}). Figure~\ref{fig:coherence}a shows the measured linewidth as a function of magnetic field and optical frequency. Echoes are observed on several satellites and in the wings of the principal \(\Cthreei\) line, where the optical depth is low enough for echo detection. These ions belong to the inhomogeneous distribution of the principal line, and their linewidths of \(\sim20~\mathrm{kHz}\) show that long-lived optical coherence is not confined to the resolved defect sites. The narrowest linewidth, \(\Gamma_h=10.9(1)~\mathrm{kHz}\), is observed on the \(+53~\mathrm{GHz}\) satellite at zero field (Fig.~\ref{fig:coherence}a, orange; inset).

The coherence closely follows the magnon spectrum. Echoes are generally absent where the optical transition lies within the exciton--magnon continuum, where absorption itself creates magnons, and as the sideband shifts to lower frequencies with increasing field, echoes are lost from progressively more of the spectrum. The \(+53~\mathrm{GHz}\) satellite keeps its echo inside the sideband above \(150~\mathrm{mT}\), but with additional dephasing. By approximately \(300~\mathrm{mT}\), as the lowest magnon branches soften towards the principal line (Fig.~\ref{fig:fielddep}a), echoes are lost across the entire spectrum, including the bright wings of the principal line and the region below it, which the sideband does not reach. This loss cannot come from optically created magnons. Above \(400~\mathrm{mT}\), the analysis in the next paragraph indicates that thermally populated magnons cause it. The softening precedes a reorientation of the ordered state, which the spin-wave model predicts over a range of fields ending close to the broad change in the sideband branches near \(0.5~\mathrm{T}\) (Supplementary Information~\ref{si:spinwave-model}). Near \(1~\mathrm{T}\), where the sideband has moved away from the principal line (Fig.~\ref{fig:fielddep}a), echoes reappear near the principal line.

\begin{figure*}[t]
\centering
\includegraphics[width=\textwidth]{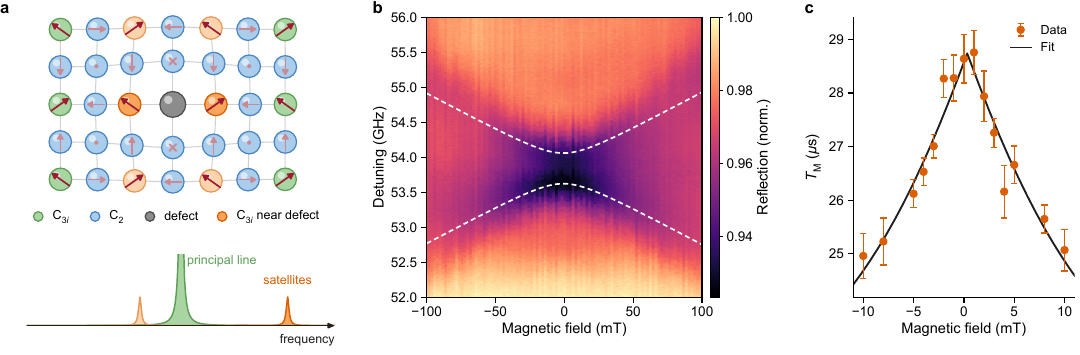}
\caption{\textbf{Defect-associated clock-like transitions.}
\textbf{a},~Schematic of a defect-perturbed region of the erbium lattice. A defect (gray) on a \(\Ctwo\) site (blue) distorts its surroundings. This shifts the transitions of nearby \(\Cthreei\) ions (orange shades) away from the principal line of bulk \(\Cthreei\) ions (green), producing discrete satellites (bottom). The defect identity and line positions are illustrative.
\textbf{b},~Normalized reflection around the \(+53~\mathrm{GHz}\) satellite versus applied magnetic field. The two components show an avoided crossing at zero field. Dashed lines are a fit to equation~(\ref{eq:hyperbola}).
\textbf{c},~Phase-memory time \(T_M\) of the lower-frequency component near zero field. The solid line is a fit of \(\Gamma_h = 1/(\pi T_M) = \Gamma_0 + a\,|\partial\nu/\partial B|\), using \(\partial\nu/\partial B\) from the fit in \textbf{b}, with \(\Gamma_0\), \(a\) and the field offset as free parameters (Methods). Error bars are \(1\sigma\) fit uncertainties.}
\label{fig:defect}
\end{figure*}

On the \(+53~\mathrm{GHz}\) satellite, the homogeneous linewidth also depends strongly on temperature (Fig.~\ref{fig:coherence}b). It remains on a low-temperature plateau before broadening rapidly, above approximately \(250~\mathrm{mK}\) at zero field and at lower temperatures as the field increases. Following Ref.~\cite{hiraishi_long_2025}, we fit the data to
\begin{equation}
\Gamma_h(T)=\Gamma_\Delta\exp\left[-\frac{\Delta}{k_BT}\right]+\Gamma_0,
\label{eq:temp_fit}
\end{equation}
where \(\Gamma_0\) is the low-temperature linewidth, \(\Delta\) is an effective activation energy, and \(\Gamma_\Delta\) is the amplitude of the thermally activated broadening. At zero field, the fit yields \(\Delta/h=52.6\pm0.9~\mathrm{GHz}\). This is far below the \(\approx210~\mathrm{GHz}\) \(\Cthreei\) ground-state spin flip, and close to the lowest calculated magnon energies, which lie at the sideband onset (Extended Data Fig.~\ref{fig:ed_mag}, Supplementary Information~\ref{si:spinwave-sets}). The \(-48~\mathrm{GHz}\) satellite, which lies below the principal line and far from the sideband, gives a similar \(\Delta/h=49.7\pm1.5~\mathrm{GHz}\) (Table~\ref{tab:temps}), so the activation energy is not specific to one defect site. With increasing field, \(\Delta/h\) decreases to \(44.2\pm2.2~\mathrm{GHz}\) at \(100~\mathrm{mT}\) and \(36\pm8~\mathrm{GHz}\) at \(200~\mathrm{mT}\), parallel to the onset of the magnon sideband, which moves from \(63.3~\mathrm{GHz}\) to \(44.6~\mathrm{GHz}\) over the same range and stays about \(10~\mathrm{GHz}\) above \(\Delta/h\) (Fig.~\ref{fig:coherence}c). Our temperatures are measured at the mixing chamber, and the actual sample temperature is typically higher~\cite{gupta_robust_2023,Kukharchyk2021}. If the sample temperature saturates near \(80\)--\(100~\mathrm{mK}\) at base, comparable to \(\mathrm{Er{:}Y_2SiO_5}\)~\cite{Kukharchyk2021}, the activation energies match the sideband onset within their uncertainties (Supplementary Information~\ref{si:temperature}). At \(400\)--\(800~\mathrm{mT}\), where the lowest magnon branches lie only \(15\)--\(20~\mathrm{GHz}\) above the ground state (Fig.~\ref{fig:fielddep}c,d), the loss of echoes independently requires a saturation temperature of at least \(70~\mathrm{mK}\). At this temperature the thermal occupation of these branches, of order \(10^{-5}\), broadens the line beyond what echoes can resolve (Fig.~\ref{fig:coherence}a), given the corresponding \(\Gamma_\Delta\approx0.5\)--\(1~\mathrm{GHz}\) (Table~\ref{tab:temps}). The dephasing therefore comes from magnon populations in both cases, created by the optical excitation within the sideband and thermally at intermediate fields, and the magnetic field tunes both through the magnon spectrum.

\section*{Defect-associated clock-like optical states}

The narrowest linewidth in Fig.~\ref{fig:coherence} occurs on the satellite transition near \(+53~\mathrm{GHz}\) detuning. Lying more than 100 inhomogeneous linewidths from the principal \(\Cthreei\) line, it arises from \(\Erion\) ions in a discrete, defect-perturbed configuration rather than from the tail of the inhomogeneous distribution~\cite{ahlefeldt_method_2013,cone_optical_1993,yamaguchi_perturbed_1999,hiraishi_optical_2026} (Fig.~\ref{fig:defect}a).

In the reflection spectrum, the satellite consists of two components separated by \(\delta=438\pm6~\mathrm{MHz}\) at zero field (Fig.~\ref{fig:defect}b), which diverge with field as
\begin{equation}
\nu_{\pm}(B)=\nu_0\pm\tfrac12\sqrt{\delta^2+\kappa^2(B-B_0)^2}
\label{eq:hyperbola}
\end{equation}
with $\kappa=21.2\pm0.4~\mathrm{GHz/T}$ and $B_0=-0.7\pm0.3~\mathrm{mT}$, within the uncertainty of the magnet's zero (Methods). This is the form expected for two states with opposite Zeeman shifts coupled with strength \(\delta/2\), whose first-order field sensitivity vanishes near zero field, so the transition is clock-like~\cite{fraval_method_2004,ortu_simultaneous_2018,ahlefeldt_minimizing_2013}. The \(-17~\mathrm{GHz}\) satellite shows a similar avoided crossing, and the \(-48~\mathrm{GHz}\) satellite is also split at zero field (Extended Data Fig.~\ref{fig:ed_6}, Extended Data Table~\ref{edtab:satellites}).

\(T_M\) is longest near zero field (Fig.~\ref{fig:defect}c) and is well described by $\Gamma_h=\Gamma_0+a|\partial\nu/\partial B|$, with $|\partial\nu/\partial B|$ from equation~(\ref{eq:hyperbola}), $\Gamma_0=11.1\pm0.1~\mathrm{kHz}$ (a separate run, within the 2\% run-to-run spread given in Methods), and an effective noise field \(a=0.38\pm0.03~\mu\mathrm{T}\). The same model predicts \(14.2\), \(15.0\), and \(15.1~\mathrm{kHz}\) at \(25\), \(100\), and \(200~\mathrm{mT}\), compared with \(13.9\), \(15.5\), and \(24.5~\mathrm{kHz}\) measured (Fig.~\ref{fig:coherence}a). The excess at \(200~\mathrm{mT}\), where the satellite lies within the magnon sideband, is consistent with additional dephasing from the exciton--magnon continuum. The enhancement in \(T_M\) is clear, and \(\Gamma_0\) must come from noise that the clock point does not suppress, such as common-mode magnetic noise or strain and electric-field noise, which act at first order since the defect breaks the inversion symmetry of the \(\Cthreei\) site.

This structure cannot come from a single \(\Erion\) ion, because in the internal field the two states of each Kramers doublet are split by hundreds of gigahertz~\cite{moon_magnetic_1968,dean_spectroscopy_1972} and cannot be coupled by time-even perturbations such as strain. The avoided crossing therefore requires an additional degree of freedom. We consider two candidates, each of which requires a coupling beyond magnetic dipole--dipole interactions (Supplementary Information~\ref{si:interactions}). In the first, optical excitation is shared between two symmetry-related \(\Erion\) ions adjacent to the defect. Excitation transfer of strength $J=\delta/2\approx 220~\mathrm{MHz}$ splits symmetric and antisymmetric combinations, in which the opposite Zeeman shifts of the two ions cancel to first order at zero field~\cite{hu_single_2022}. Magnetic dipole--dipole coupling between the optical transitions gives only $J\lesssim 27~\mathrm{MHz}$, so this picture requires defect-enabled electric-dipole coupling~\cite{ahlefeldt_precision_2013} or exchange, which is important in \(\ErO\)~\cite{moon_magnetic_1968,narang_nature_2014}. In the second, the erbium ion couples to the spin of the defect itself, so that optical excitation can also flip the defect spin~\cite{ahlefeldt_eu3_2010}. For the Kramers ions other than erbium, dipolar fields alone do not reproduce the measured gap and slope, so this picture also requires a coupling that changes on excitation. In the first picture, \(\kappa\) is bounded by the \(\Cthreei\) \(g\) tensor, because no line can shift faster than a single ion, giving \(\kappa\lesssim22~\mathrm{GHz/T}\) (Supplementary Information~\ref{si:interactions-pair}). In the second, \(\kappa\) is set by the unknown defect moment. In a single crystal, \(\kappa\) is fixed by the pair geometry, so orientation-resolved measurements can verify the first picture directly.

\section*{Discussion and outlook}

The low-temperature homogeneous linewidth remains far above the radiative limit of approximately \(30~\mathrm{Hz}\). Phonon-driven dephasing should be negligible, since the relevant phonon energies, set by magnetic splittings of tens to hundreds of gigahertz, far exceed $k_BT$, and thermal magnons are frozen out below \(\sim250~\mathrm{mK}\) at zero field. Power-dependent echoes show no evidence of instantaneous spectral diffusion (Fig.~\ref{fig:ed_5}b). Three-pulse echoes instead point to spectral diffusion. The effective linewidth grows linearly with waiting time, without saturation up to \(172~\mu\mathrm{s}\) (Fig.~\ref{fig:ed_5}c), and the strong variation of coherence between satellites points to the local environment of each erbium site. Plausible sources include $^{167}\Er$ nuclear spins (22.9\% natural abundance), whose flips change the dipolar field at neighboring sites by up to \(4~\mu\mathrm{T}\) (Supplementary Information~\ref{si:echoes-nuclear}), defect-related fluctuators, and strain or charge noise in the ceramic~\cite{fukumori_subkilohertz_2020}. Isotopically purified single crystals could address all three and remove the averaging over grains, enabling sharper optical and magnon spectra and a more quantitative description of their coupling.

These results open several immediate directions. Single-crystal \(\ErO\) grows epitaxially on silicon~\cite{michael_growth_2008}, which offers a route to placing a coherent optical antiferromagnet directly inside nanophotonic and magnonic circuits. Its magnons couple to telecom transitions through the magnon-assisted sideband, so the same system could enable efficient microwave-to-optical transduction~\cite{everts_microwave_2019,puel_enhancement_2025}. Its defect-associated clock-like centers could provide long-lived states for quantum processing within a stoichiometric lattice~\cite{ahlefeldt_quantum_2020}. Broadly, every ion in such a magnet is both a coherent optical emitter and a local probe of the magnetic order around it. Applying these methods to other stoichiometric rare-earth magnets could give optical access to the quantum fluctuations of magnetic order. The most promising candidates are hosts with few nuclear spins, such as oxides, and frustrated or quantum-critical lattices. More generally, this approach could make magnetism a design parameter for quantum technologies rather than a constraint on them.

\section*{Methods}
\noindent\textbf{Material preparation} The transparent \(\ErO\) polycrystalline samples were fabricated by sintering \(\ErO\) nanocrystals, following a preparation method for \(\mathrm{Y_2O_3}\) ceramics reported in Ref.~\cite{Zhang2017}. The grain size is about \(1~\mu\mathrm{m}\). The sample was polished to a surface finish of \(2~\mathrm{nm}\) Ra. At \(1200~\mathrm{nm}\), the axial optical transmission through \(1~\mathrm{mm}\) is \(80\%\) and the transmitted scattering coefficient is \(0.034~\mathrm{dB/mm}\). Measurements were performed on a \(6.4\times6.4~\mathrm{mm^2}\) plate of thickness \(500~\mu\mathrm{m}\).

\noindent\textbf{Cryogenic optical setup}
The sample was placed on a gold-coated mirror on a copper holder and held by a copper clip, which provides thermal anchoring and mechanical stability. The holder was anchored to the mixing chamber of a BlueFors LD250 dilution refrigerator with a base temperature of \(7~\mathrm{mK}\). All quoted temperatures were measured at the mixing chamber. Because of finite thermal conductance and optical illumination, the sample temperature at base may be higher. Unless otherwise stated, measurements were taken at zero applied field and base temperature (\(7~\mathrm{mK}\) at the mixing chamber).

Magnetic fields were applied with a superconducting \(1/0.4/0.4~\mathrm{T}\) vector magnet, along its \(1~\mathrm{T}\) axis unless otherwise noted. For all field-dependent  measurements, the field lies in the plane of the sample.  The field at zero magnet current depends on the magnet's history. The zero-sensitivity point obtained from the \(T_M\) data in Fig.~\ref{fig:defect}c lies \(1.0\pm0.3~\mathrm{mT}\) above that from the reflection measurement in Fig.~\ref{fig:defect}b, consistent with a history-dependent remanent field, so we leave the field offset free in the fit of Fig.~\ref{fig:defect}c.

Light from a fiber-coupled tunable diode laser (Toptica CTL-1500) was routed through a fiber circulator to a cryogenic fiber-coupled lens doublet. The lens doublet focuses the light through the sample onto the mirror with a spot diameter of \(10.4~\mu \mathrm{m}\), and the focus was adjusted with an attocube nanopositioner. The reflected light passes through the sample a second time and is collected into the same fiber mode, so the reflection signal is dominated by double-pass transmission. A schematic of the setup is shown in Fig.~\ref{fig:ed_1}. For reflection and transmission spectroscopy, the light passed through a variable optical attenuator (VOA) and an acousto-optic modulator (AOM) before the circulator and was detected with a high-gain photodetector (FEMTO). In reflection, the fiber circulator separates the incident and returning light. For photoluminescence-excitation (PLE), lifetime, and photon-echo measurements, pulses were generated by cascaded AOMs (combined extinction ratio \(\approx 100~\mathrm{dB}\)) followed by the VOA, and the collected light was detected with a superconducting nanowire single-photon detector (SNSPD). For echoes, an additional shutter AOM in the detection path was opened only after the excitation pulses. Transmission spectra were recorded at zero field in a separate configuration in the same cryostat and at the same temperature, in which two fiber collimators (Thorlabs) produce and collect a collimated beam that passes through the sample. A wavemeter (HighFinesse) monitored the laser frequency. Reflection and transmission spectra were recorded by slowly ramping the laser over \(30~\mathrm{GHz}\) and stitching successive scans together on the wavemeter frequency axis.

\noindent\textbf{Spectroscopy and optical model}
Lifetimes were obtained from single-exponential fits to the PLE decay following the excitation pulse (Fig.~\ref{fig:ed_3}). The sideband onset in Fig.~\ref{fig:coherence}c is the detuning at which the photoluminescence lifetime begins to drop, found by extrapolating the edge of the lifetime suppression back to the off-resonant lifetime. Its uncertainty is half the width of the edge. Reflection and transmission spectra were fitted jointly with a transfer-matrix model of the sample slab, in which the \(\Cthreei\) transition is a magnetic-dipole Voigt resonance in the permeability with a Clausius--Mossotti local field correction. Satellites and the magnon sideband were excluded from the fit. Model details and parameters are given in Supplementary Information~\ref{si:model}. For the field-dependent reflection maps (Figs.~\ref{fig:fielddep}c,d and~\ref{fig:defect}b, Extended Data Fig.~\ref{fig:ed_6}e,f, and Fig.~\ref{fig:ed_4}), each trace was rescaled by a single factor to a common off-resonant reflection level, correcting for drift of the laser power between field steps.

\noindent\textbf{Spin-wave model}
Each \(\Erion\) is described by a pseudospin \(\tfrac12\) with the measured \(g\) tensors of \(\mathrm{Er{:}Y_2O_3}\), coupled by the dipolar interaction and by symmetry-allowed exchange tensors on bonds up to \(5.45\)~\AA. Magnons are calculated in linear spin-wave theory about the magnetic structure of Ref.~\cite{moon_magnetic_1968}, with the classical state followed in applied field and averaged over field directions for the polycrystalline sample. Because the exchange of \(\ErO\) is not known, we construct exchange sets constrained by the zero-field sideband, the measured \(\Cthreei\) splitting, and the magnetic structure of Ref.~\cite{moon_magnetic_1968}, and show one that also reproduces the onset in field (Supplementary Information~\ref{si:spinwave-sets}).

\noindent\textbf{Photon-echo measurements}
Pulse durations were chosen at each spectral position to maximize the echo amplitude, typically \(1.3\)--\(1.5~\mu \mathrm{s}\) for the second pulse, at a peak power of \(\approx350~\mu\mathrm{W}\) at the cryostat input. For echo measurements, the laser was locked to a high-finesse reference cavity (Stable Laser Systems) using the Pound--Drever--Hall technique, with an electro-optic modulator providing a tunable frequency offset, giving a linewidth below 1 kHz. Echo intensities were fitted to \(I(\tau)=I_0\exp[-2(2\tau/T_M)^{x}] +I_{\mathrm{bg}}\), giving $x\approx1.5$--$3$, where \(\tau\) is the separation between pulse centers. Uncertainties on \(T_M\) are 1\(\sigma\) fit uncertainties. Repeated measurements of the clock point \(T_M\) on different days and cooldowns give a spread of about 2\%, comparable to these uncertainties.

\section*{Acknowledgments}
We acknowledge valuable discussions with Rose Ahlefeldt and Michael Flatt\'e. M.S. was primarily supported by the University of Chicago Materials Research Science and Engineering Center, which is funded by NSF under award number DMR-2011854. T.Z., M.S., and M.M. acknowledge support from the Gordon and Betty Moore Foundation, Grant No. GBMF12763, and the NSF QLCI for Hybrid Quantum Architectures and Networks (NSF award 2016136).



\bibliography{Er2O3CoherenceRefs}

\clearpage
\onecolumngrid
\setcounter{figure}{0}      
\renewcommand{\figurename}{Extended Data Fig.}
\renewcommand{\theHfigure}{ED\arabic{figure}} 

\begin{figure*}
\centering
\includegraphics[width=\textwidth]{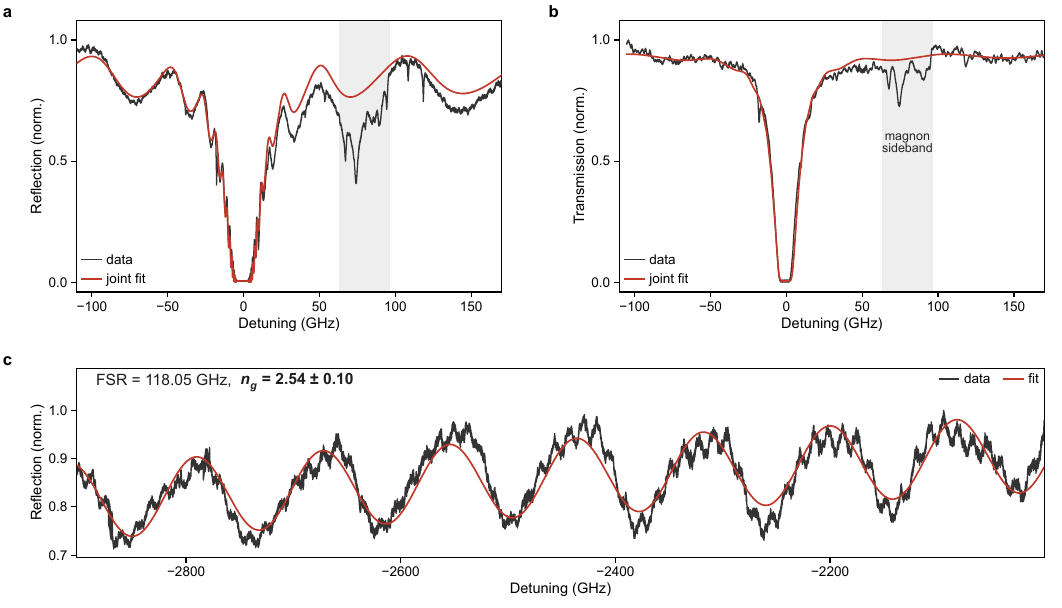}

\caption{\textbf{Joint reflection--transmission spectrum and far-detuned group index.}
\textbf{a},\textbf{b},~Zero-field reflection (\textbf{a}) and transmission (\textbf{b}) (black), with a single joint fit using one parameter set (red). Satellites and the magnon sideband (shaded) are excluded from the fit, so the fit departs from the data there.
\textbf{c},~Reflection 2.0--2.9~THz below the principal line (black), fitted with a linear baseline plus a constant-period sinusoid (red). The fringe spacing, \(\mathrm{FSR} = 118.05~\mathrm{GHz}\), gives a group index \(n_g = c/(2L\,\mathrm{FSR}) = 2.54 \pm 0.10\) for a sample thickness \(L = 500 \pm 20~\mu\mathrm{m}\), whose uncertainty dominates that of \(n_g\).}
\label{fig:ed_2}
\end{figure*}

\renewcommand{\tablename}{Extended Data Table}
\renewcommand{\theHtable}{ED\arabic{table}} 
\begin{table*}
\caption{\textbf{Properties of the prominent satellite transitions.}
\(\Gamma_\mathrm{inh}\), inhomogeneous linewidth (FWHM, per component for split satellites) from Voigt fits to the zero-field reflection (Extended Data Fig.~\ref{fig:ed_6}). \(T_1\), zero-field photoluminescence lifetime (Fig.~\ref{fig:ple_lifetime}e). \(\Gamma_\mathrm{h}\), zero-field homogeneous linewidth from two-pulse echoes (Fig.~\ref{fig:coherence}a). \(\delta\) and \(\kappa\), zero-field splitting and differential field sensitivity from fits to equation~(\ref{eq:hyperbola}) (Fig.~\ref{fig:defect}, Extended Data Fig.~\ref{fig:ed_6}). --, not determined: no echo was detected on the \(+108~\mathrm{GHz}\) satellite, and the \(-48~\mathrm{GHz}\) satellite was too weak for field-dependent measurements. N/A, single-component satellite.}
\label{edtab:satellites}
\begin{ruledtabular}
\begin{tabular}{cccccc}
Detuning & $\Gamma_\mathrm{inh}$ & $T_1$ & $\Gamma_\mathrm{h}$ & $\delta$ & $\kappa$ \\
(GHz) & (MHz) & (ms) & (kHz) & (MHz) & (GHz/T) \\
\hline
$-48$   & $257\pm10$, $296\pm27$ & $7.42\pm0.09$ & $15.1\pm0.1$ & $247\pm11$ & -- \\
$-17$ & $340\pm40$, $450\pm30$ & $9.19\pm0.06$ & $19.8\pm0.1$ & $303\pm13$ & $11.2\pm0.3$ \\
$+53$   & $459\pm11$, $443\pm15$ & $5.49\pm0.05$ & $10.9\pm0.1$ & $438\pm6$ & $21.2\pm0.4$ \\
$+108$  & $550\pm40$ & $5.18\pm0.07$ & -- & N/A & N/A \\
$+118$  & $670\pm20$ & $5.55\pm0.05$ & $17.7\pm0.1$ & N/A & N/A \\
\end{tabular}
\end{ruledtabular}
\end{table*}

\begin{figure*}
\centering
\includegraphics[width=\textwidth]{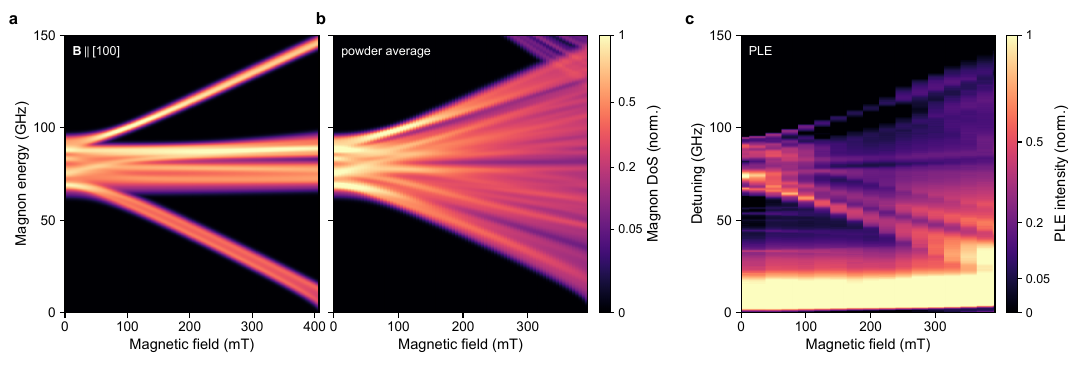}
\caption{\textbf{Calculated magnon spectrum and the magnon sideband.}
\textbf{a},\textbf{b},~Calculated magnon density of states versus applied field, for field along [100] (\textbf{a}) and averaged over 30 field directions to model the polycrystalline sample (\textbf{b}). The calculation uses one of several exchange sets that reproduce the sideband onset from 0 to 400~mT (Table~\ref{tab:exchange}, Supplementary Information~\ref{si:spinwave-sets}). The data do not determine the exchange uniquely. The maps end at the first change of the ordered state (in \textbf{b}, the earliest across field directions). Beyond that point the calculation, which is restricted to the 32-site magnetic cell, is unreliable. Fields are those of a spherical sample, which differ from those of the plate by less than 45~mT over this range (Supplementary Information~\ref{si:spinwave-model}).
\textbf{c},~Measured PLE versus applied field and detuning (as in Fig.~\ref{fig:fielddep}a) over the same range as \textbf{b}. The color scale spans the off-resonant background to the sideband maximum and saturates on the principal line. Magnon energies in \textbf{a},\textbf{b} are measured from the ground state and detunings in \textbf{c} from \(194~\mathrm{THz}\). The two scales coincide at zero field, and the principal line shifts up by at most about \(4.5~\mathrm{GHz}\) over this range (Supplementary Information~\ref{si:ysplit-summary}).}
\label{fig:ed_mag}
\end{figure*}

\begin{figure*}
\centering
\includegraphics[width=\textwidth]{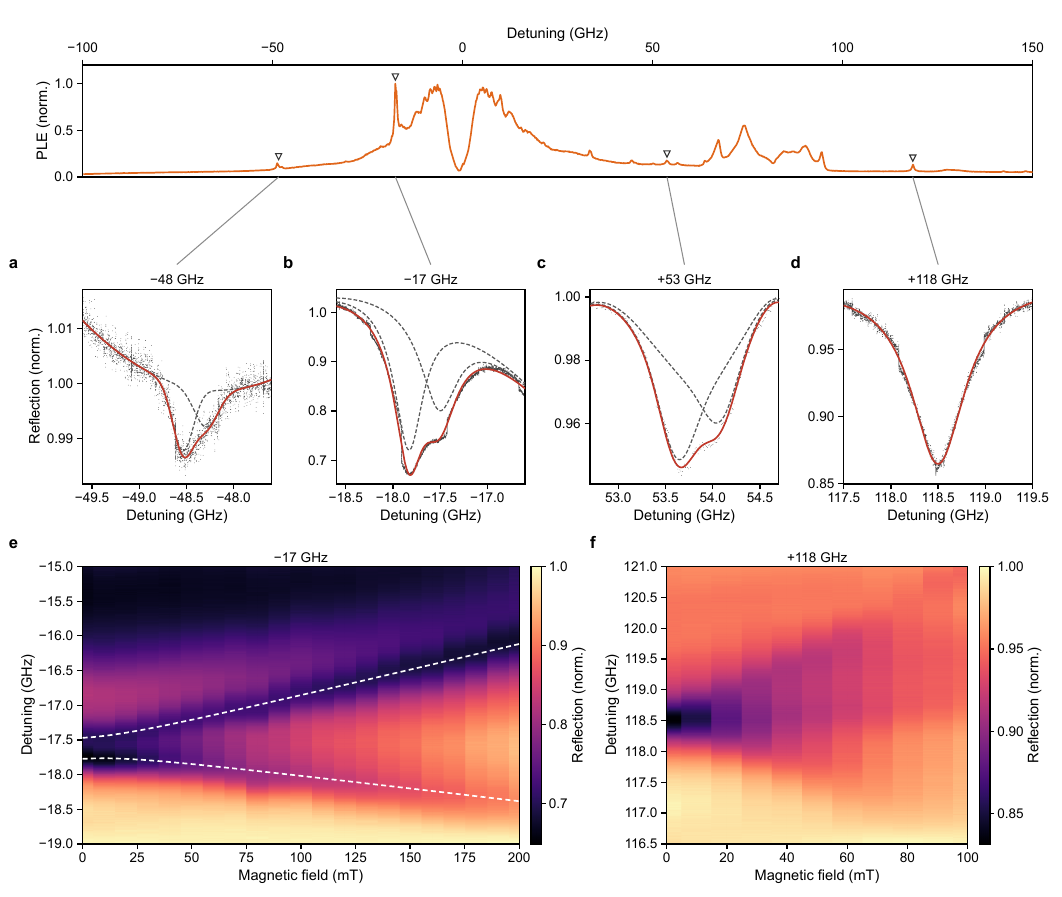}
\caption{\textbf{Satellite transitions.}
Top, zero-field PLE spectrum (as in Fig.~\ref{fig:ple_lifetime}d). Triangles mark the satellites shown in \textbf{a}--\textbf{d}.
\textbf{a}--\textbf{d},~Zero-field reflection around the \(-48~\mathrm{GHz}\) (\textbf{a}), \(-17~\mathrm{GHz}\) (\textbf{b}), \(+53~\mathrm{GHz}\) (\textbf{c}) and \(+118~\mathrm{GHz}\) (\textbf{d}) satellites, with Voigt fits on a smooth background (red) and individual components (dashed). The first three have two components, and the \(+118~\mathrm{GHz}\) satellite has one. Fitted parameters are listed in Extended Data Table~\ref{edtab:satellites}.
\textbf{e},~Reflection around the \(-17~\mathrm{GHz}\) satellite versus applied field. Dashed lines are a fit to equation~(\ref{eq:hyperbola}) with \(\delta = 303~\mathrm{MHz}\) and \(\kappa = 11.2~\mathrm{GHz/T}\), plus a common shift of \(1.9~\mathrm{GHz/T}\).
\textbf{f},~Reflection around the \(+118~\mathrm{GHz}\) satellite versus applied field. The line broadens with field and shows no avoided crossing.}
\label{fig:ed_6}
\end{figure*}

\clearpage
\onecolumngrid
\setcounter{figure}{0}\setcounter{table}{0}\setcounter{equation}{0}\setcounter{section}{0}
\renewcommand{\thesection}{S\arabic{section}}
\renewcommand{\figurename}{Fig.}
\renewcommand{\thefigure}{S\arabic{figure}}
\renewcommand{\tablename}{Table}
\renewcommand{\thetable}{S\arabic{table}}
\renewcommand{\theequation}{S\arabic{equation}}
\renewcommand{\theHfigure}{S\arabic{figure}}
\renewcommand{\theHtable}{S\arabic{table}}
\renewcommand{\theHequation}{S\arabic{equation}}
\renewcommand{\theHsection}{S\arabic{section}}

\section*{Supplementary Information}

\begin{figure*}[h!]
\centering
\includegraphics[width=\textwidth]{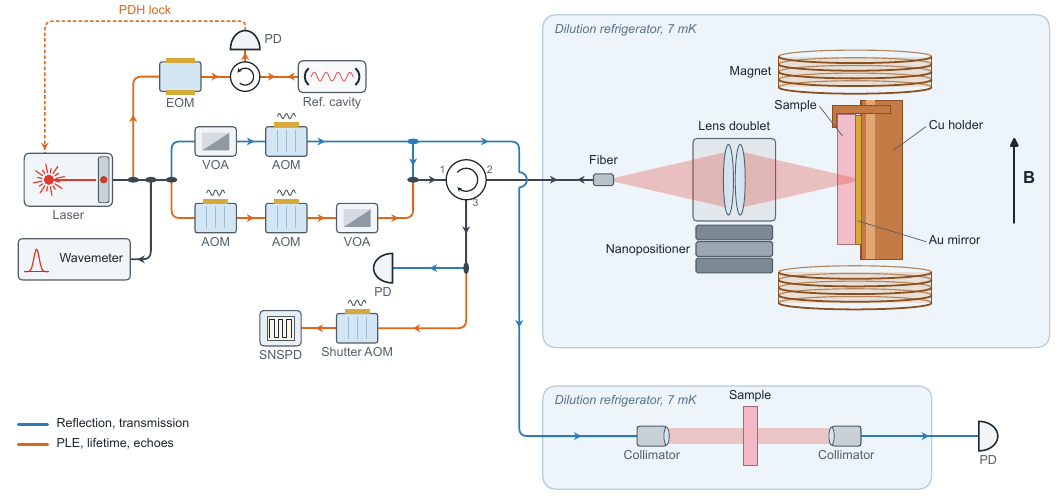}
\caption{\textbf{Experimental setup.}
Light from a tunable diode laser is routed through a fiber circulator to a cryogenic lens doublet on a nanopositioner, which focuses it through the sample onto a gold mirror on a copper holder. The reflected light passes through the sample a second time and returns through the circulator. Blue, path for reflection and transmission spectroscopy. Orange, path for photoluminescence-excitation, lifetime, and photon echo measurements, with cascaded AOMs for pulse generation and a shutter AOM that opens the detection path only after the excitation pulses. Transmission spectra were recorded in a separate configuration of the same cryostat (bottom), in which two fiber collimators produce and collect a collimated beam through the sample. Fiber taps after the laser feed a wavemeter and, for photon echoes, a Pound--Drever--Hall lock. The magnetic field is applied in the plane of the sample. VOA, variable optical attenuator; AOM, acousto-optic modulator; EOM, electro-optic modulator; PD, photodiode; SNSPD, superconducting nanowire single-photon detector.
}
\label{fig:ed_1}
\end{figure*}

\begin{figure*}[h!]
\centering
\includegraphics[width=\textwidth]{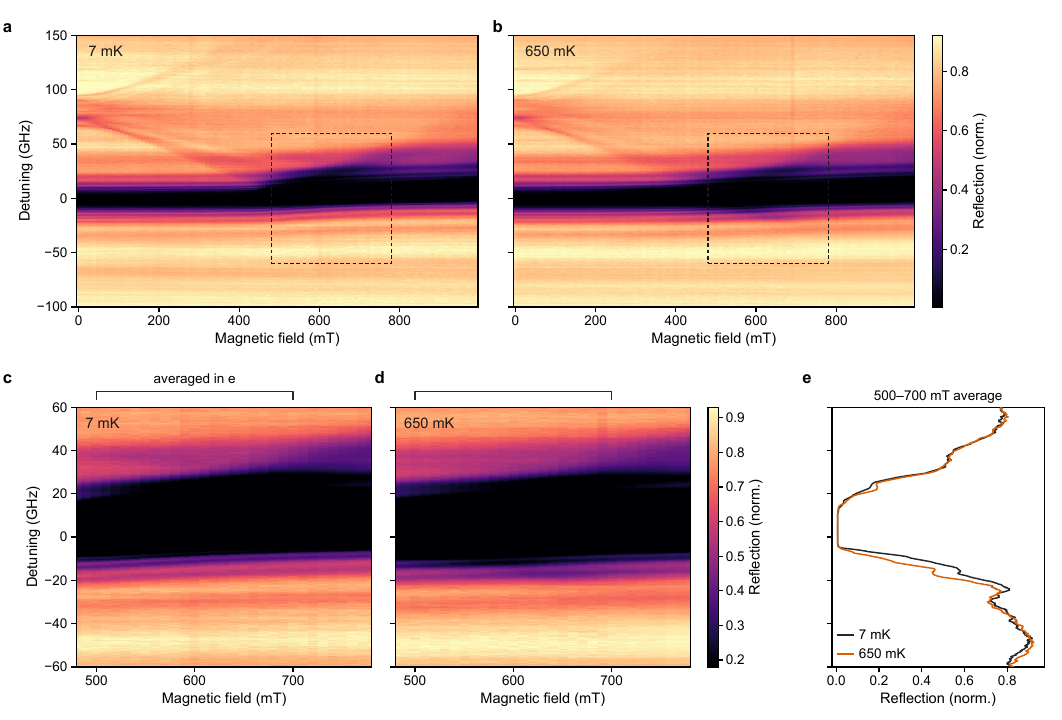}
\caption{\textbf{Reflection spectra at \(7~\mathrm{mK}\) and \(650~\mathrm{mK}\).}
\textbf{a},\textbf{b},~Reflection versus applied magnetic field and detuning at \(7~\mathrm{mK}\) (\textbf{a}) and \(650~\mathrm{mK}\) (\textbf{b}), on a color scale shared by both temperatures. Horizontal stripes at fixed detunings are etalon fringes. The dashed box marks the range of \textbf{c},\textbf{d}, which is also the range of Fig.~\ref{fig:fielddep}c of the main text. 
\textbf{c},\textbf{d},~The same data within this range, on a color scale rescaled to it, so the optically opaque region saturates.
\textbf{e},~Spectra averaged over \(500\)--\(700~\mathrm{mT}\), the range of main text Fig.~\ref{fig:fielddep}d. On heating, reflection decreases on the low-frequency side of the principal line, between about \(-25\) and \(-5~\mathrm{GHz}\) detuning, implying increased absorption. On the high-frequency side, reflection increases slightly around \(20~\mathrm{GHz}\), implying decreased absorption. Figure~\ref{fig:fielddep}c,d of the main text shows these changes as \(\Delta R\). Temperatures are measured at the mixing chamber.}
\label{fig:ed_4}
\end{figure*}

\clearpage

\begin{figure}[h]
\centering
\includegraphics[width=\textwidth]{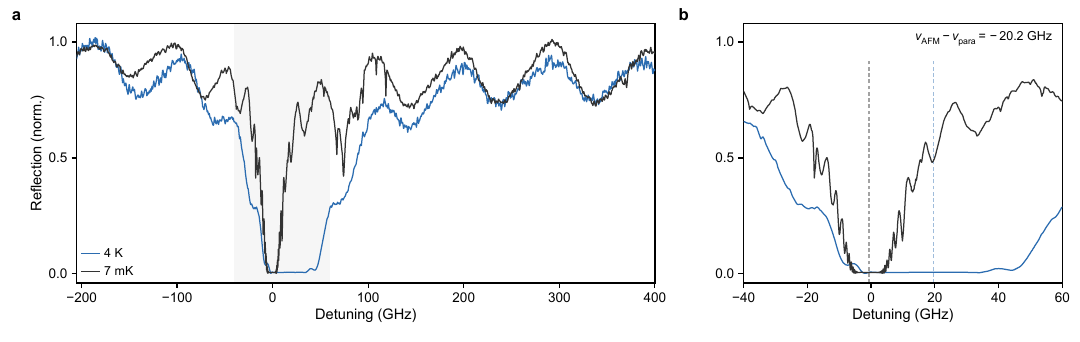}
\caption{\textbf{Reflection above and below the N\'eel temperature.} 
\textbf{a},~Zero-field reflection of the \(\Cthreei\) transition at \(4~\mathrm{K}\) (above \(T_N=3.4~\mathrm{K}\)) and \(7~\mathrm{mK}\). The interference fringes coincide, and the principal line is much narrower in the ordered phase. Shading marks the range of \textbf{b}.
\textbf{b},~Zoom into the shaded region of \textbf{a}. Dashed lines mark the line centers, taken as the midpoints of the opaque cores. The shift \(\nu_\mathrm{AFM}-\nu_\mathrm{para}\) contains \(\tfrac12(\Delta_g-\Delta_e)\) and a magnetostrictive contribution.
}
\label{fig:4K}
\end{figure}

\snote{Magnetic splittings of \(\mathrm{Z_1}\) and \(\mathrm{Y_1}\) doublets}{si:ysplit}
Below \(T_N\), the internal field \(\mathrm{\textbf{B}_{int}}\) splits the \(\mathrm{Z_1}\) and \(\mathrm{Y_1}\) Kramers doublets of the \(\Cthreei\) ion by \(\Delta_g\) and \(\Delta_e\) (Fig.~\ref{fig:ple_lifetime}c of the main text). This section collects evidence that both splittings, which set the energies of single-ion spin flips, are of order \(200~\mathrm{GHz}\), far above the \(60\)--\(95~\mathrm{GHz}\) range of the magnon sideband, and that the principal line is spin-preserving.
\ssub{Ground state}{si:ysplit-ground}
The \(\mathrm{Z_1}\) splitting has been observed directly in far-infrared absorption around \(210~\mathrm{GHz}\)~\cite{dean_spectroscopy_1972}.
\ssub{Excited state from the N\'eel transition}{si:ysplit-neel}
The principal line, \(\ket{g,-}\rightarrow{}\ket{e,-}\), lies at 
\begin{equation}
\nu_\mathrm{AFM}=\nu_\mathrm{para}+\tfrac12(\Delta_g-\Delta_e),
\label{eq:prinicpal}    
\end{equation}
where \(\nu_\mathrm{para}\) is the transition frequency between the unsplit doublets. Above \(T_N\), the ordered moments and the internal field \(\mathrm{\textbf{B}_{int}}\) vanish, so at zero applied field the line returns to \(\nu_\mathrm{para}\). Fig.~\ref{fig:4K} compares the reflection spectra at \(7~\mathrm{mK}\) and \(4~\mathrm{K}\), which is above \(T_N=3.4~\mathrm{K}\). Taking the line center as the midpoint of the opaque core, the principal line shifts by \(\nu_\mathrm{AFM}-\nu_\mathrm{para}=-20.2~\mathrm{GHz}\) upon ordering, so equation~(\ref{eq:prinicpal}) gives \(\Delta_e=\Delta_g-2(\nu_\mathrm{AFM}-\nu_\mathrm{para})\approx250~\mathrm{GHz}\). The measured shift also contains a contribution from the magnetostrictive expansion of the lattice below \(T_N\), which shifts the optical lines by up to several tens of gigahertz for the levels in Refs.~\cite{bloor_spectroscopic_1970,dean_spectroscopy_1972}. Since \(\Delta_e\) depends on twice this contribution, which is not known for \(\mathrm{Y_1}\), the estimate is approximate. The center of the broad, opaque line at \(4~\mathrm{K}\) is uncertain by a few gigahertz, which adds much less.
\ssub{Dipolar estimate}{si:ysplit-dipolar}
By symmetry, \(\mathrm{\textbf{B}_{int}}\) at the \(\Cthreei\) site lies along its threefold axis, so only \(g_\parallel\) enters the splittings, \(\Delta=g_\parallel\mu_BB_{\mathrm{int}}/h\). We compute the dipolar field at \(\Cthreei\) sites from the magnetic structure of Ref.~\cite{moon_magnetic_1968}. The sum over a sphere converges to within 1\% for radii above \(30\)~\AA{} and gives \(B_\mathrm{dip}=0.96~\mathrm{T}\) at the \(\Cthreei\) site, parallel to its moment along the local \(\langle111\rangle\) axis. The \(g\) tensors of the \(\Cthreei\) site have not been measured in \(\ErO\), so we use those of \(\mathrm{Er{:}Y_2O_3}\), \(g_\parallel=12.2\) for \(\mathrm{Z_1}\) and \(g_\parallel=13.8\) for \(\mathrm{Y_1}\)~\cite{bottger_optical_2025,reinemer_optical_2003}. The two oxides are isostructural, with the same \(\Cthreei\) coordination and lattice constants that differ by roughly 0.5\%, so their crystal-field wavefunctions and \(g\) tensors are expected to be similar. This holds for the ground state, since the \(\mathrm{Z_1}\) moment implied by the \(\mathrm{Er{:}Y_2O_3}\) value, \(\tfrac12g_\parallel\mu_B=6.1~\mu_B\), agrees with the ordered moment of \(6.06\pm0.23~\mu_B\) measured by neutron diffraction in \(\ErO\)~\cite{moon_magnetic_1968}. With these values, the dipolar field gives \(\Delta_g^\mathrm{dip}=164~\mathrm{GHz}\), compared with the measured \(210~\mathrm{GHz}\). The difference is attributed to exchange~\cite{dean_spectroscopy_1972}. For the excited state, \(\Delta_e^\mathrm{dip}=185~\mathrm{GHz}\).

\ssub{Two-ion transitions with \(\Ctwo\) neighbors}{si:ysplit-twoion}
The \(\Ctwo\) sublattice carries smaller ordered moments, \(5.36~\mu_B\)~\cite{moon_magnetic_1968}, and its ground-state splitting is small~\cite{bloor_spectroscopic_1970,dean_spectroscopy_1972}, so a \(\Cthreei\) optical excitation accompanied by a spin flip of a neighboring \(\Ctwo\) ion could fall within the sideband window. If such \(\Ctwo\) flips were dispersionless, these two-ion transitions would give one line per shell of \(\Ctwo\) neighbors, offset from one another by the change in the \(\Cthreei\)--\(\Ctwo\) interaction when the \(\Cthreei\) ion is excited. Its moment grows by \(g_\parallel^\mathrm{Y_1}/g_\parallel^\mathrm{Z_1}-1\approx13\%\). The dipolar field of a \(\Cthreei\) ion at its nearest \(\Ctwo\) neighbors is \(\approx135~\mathrm{mT}\) at \(3.49\)~\AA{} and \(\approx152~\mathrm{mT}\) at \(3.98\)~\AA{} (Supplementary Information~\ref{si:interactions-defect}), so excitation changes it by \(\approx20~\mathrm{mT}\) and shifts the \(\Ctwo\) flip energy by at most \(2\times5.36~\mu_B\times20~\mathrm{mT}/h\approx3~\mathrm{GHz}\). The excitation-induced change in exchange, estimated from the excess of the measured over dipolar splittings of \(\mathrm{Z_1}\) and \(\mathrm{Y_1}\) (\(\approx46\) and \(\approx65~\mathrm{GHz}\), summed over all neighbors), is of similar size per bond. Local two-ion transitions would therefore cluster within a few gigahertz, whereas the sideband spans \(\approx35~\mathrm{GHz}\) with gigahertz-wide features, which requires dispersion of the spin excitations, as in the magnon picture of the main text. 

\ssub{Summary}{si:ysplit-summary}
The N\'eel-transition shift gives an approximate \(\Delta_e\approx250~\mathrm{GHz}\). This exceeds the dipolar estimate of \(185~\mathrm{GHz}\) by a fraction similar to that by which exchange raises \(\Delta_g\) above its dipolar value. Since \(g_\parallel\) is large in both doublets, the spin-preserving principal line shifts with applied field only with the difference of the two \(g\) values, at most \(\mu_B(g_\parallel^\mathrm{Y_1}-g_\parallel^\mathrm{Z_1})/2h\approx11~\mathrm{GHz/T}\), whereas the spin-flip transition \(\ket{g,-}\rightarrow{}\ket{e,+}\) would shift with their sum, \(\mu_B(g_\parallel^\mathrm{Z_1}+g_\parallel^\mathrm{Y_1})/2h\approx180~\mathrm{GHz/T}\) along the moment. The weak field dependence of the principal line (Fig.~\ref{fig:fielddep}a of the main text) therefore confirms its spin-preserving character, and no absorption lines with the spin-flip field dependence were detected up to \(+500~\mathrm{GHz}\) at \(7~\mathrm{mK}\). Single-ion spin flips in both doublets are therefore expected to lie well above the magnon sideband.

\snote{Optical model and joint fit}{si:model}

The \(\Cthreei\) optical transition is modeled as a magnetic-dipole resonance in the relative permeability~\cite{berrington_negative_2023,berrington_optical_nodate}, including a Clausius--Mossotti local-field correction,
\begin{equation}
\mu_r(\omega)=\frac{1+\frac{2}{3}\rho\,\alpha_m(\omega)/\mu_0}{1-\frac{1}{3}\rho\,\alpha_m(\omega)/\mu_0},
\label{eq:cm}
\end{equation}
where \(\rho=6.8\times10^{21}~\mathrm{cm^{-3}}\) is the \(\Cthreei\) density and \(\alpha_m\) is a complex Voigt resonance with Lorentzian and Gaussian widths \(\gamma_L\) and \(\gamma_G\) (FWHM). In the Lorentzian limit,
\begin{equation}
\alpha_m(\omega)=\frac{\mu_0 e^2 f}{2\varepsilon_0 m\omega_0}\,\frac{1}{\omega_0-\omega-i\gamma_L/2},
\end{equation}
so that the magnetic susceptibility of a transition with oscillator strength \(f\) equals the electric susceptibility of an electric-dipole transition with the same \(f\). The oscillator strength is quoted per \(\Cthreei\) ion, assuming that the full \(\Cthreei\) density contributes to the principal line. The permittivity \(\varepsilon_r\) is the off-resonant background \(n_0^2\) plus the electric-dipole resonance of the \(\Ctwo\) line at \(1535.6~\mathrm{nm}\), which enters through its dispersion.

With \(\zeta_1=\sqrt{\mu_r/\varepsilon_r}\) (\(\mathrm{Re}\,\zeta_1\geq0\)), \(n_1=\sqrt{\varepsilon_r\mu_r}\) (\(\mathrm{Im}\,n_1\geq0\)), \(k_1=n_1\omega/c\), and \(r_{01}=(\zeta_1-1)/(\zeta_1+1)\), the detected fields are
\begin{align}
E_R &\propto c_\mathrm{fs}\,r_{01}+\frac{(1-r_{01}^2)\,e^{2ik_1L}R_b}{1+\eta_R\,r_{01}e^{2ik_1L}R_b},\\
E_T &\propto \frac{(1-r_{01}^2)\,e^{ik_1L}}{1-\eta_T\,r_{01}^2e^{2ik_1L}}.
\end{align}
Here \(R_b=-(r_{01}+e^{2ik_0d})/(1+r_{01}e^{2ik_0d})\), with \(k_0=\omega/c\), is the reflection, seen from inside the sample, of its back surface, an air gap of thickness d, and a perfect mirror. \(c_\mathrm{fs}\) is a complex ratio between the collected front-surface and double-pass fields, and \(\eta_{R,T}\) account for the reduced overlap of multiply reflected beams. Each detected signal is scaled by a fitted amplitude. Reflection and transmission are fitted jointly and share all material parameters. Satellites and the magnon sideband are excluded from the fit. The fits are shown in Extended Data Fig.~\ref{fig:ed_2}a,b, and the parameters are listed in Table~\ref{tab:model}.

The line center is optically opaque. The fitted peak absorption is \(\approx 2.5\times10^4~\mathrm{cm^{-1}}\), so the single-pass optical depth reaches \(\sim10^3\), and the double-pass transmission is below 1\% within \(\pm5~\mathrm{GHz}\) of the center. The fit is therefore constrained by two features of the spectra. The first is the dispersion-induced chirp of the reflection fringes near the line, which scales as \(f\). The second is the absorption in the wings, which scales as \(f\gamma_L\) and is constrained mainly by the transmission spectrum, where the fringes are weak. The Lorentzian width is therefore set by the wings of the inhomogeneous distribution, as expected for broadening by dilute point defects, which produces a Lorentzian lineshape~\cite{Stoneham1969}. The opaque core does not constrain \(\gamma_G\), and we report the fit with \(\gamma_G=0\). A Gaussian contribution to the line cannot be excluded. We present the best-fit values without quantified uncertainties.  

\begin{table}[h]
\caption{\textbf{Parameters of the optical model.}}
\label{tab:model}
\begin{ruledtabular}
\begin{tabular}{lc}
\multicolumn{2}{l}{\textbf{C$_{3i}$ principal line}}\\
Oscillator strength, $f$ & $4.0\times10^{-8}$\\
Lorentzian width, $\gamma_L/2\pi$ (FWHM) & 460~MHz\\
Gaussian width, $\gamma_G/2\pi$ (FWHM) & 0 (fixed)\\
Line center (detuning from 194~THz) & $-0.54$~GHz\\[2pt]
\multicolumn{2}{l}{\textbf{Background and sample}}\\
Background index, $n_0$ & $2.52$\\
C$_2$ oscillator strength (electric dipole) & $2.5\times10^{-7}$\\
Thickness, $L$  & 500~$\mu$m (fixed)\\
Air gap & 2.47~$\mu$m\\[2pt]
\multicolumn{2}{l}{\textbf{Collection}}\\
Front-surface ratio, $|c_\mathrm{fs}|$, $\arg c_\mathrm{fs}$ & 0.15, 0.49 rad\\
Etalon overlap, $\eta_R$\,/\,$\eta_T$ & 0.23\,/\,0.027\\
\end{tabular}
\end{ruledtabular}
\end{table}
\snote{Group index and radiative lifetime}{si:index}

The off-resonant refractive index of the sample, \(n_0\), sets the magnetic-dipole radiative rate and enters the optical model (Supplementary Information~\ref{si:model}). We obtain it from the reflection fringes and check it against the measured photoluminescence lifetime.
\ssub{Group index}{si:index-group}
Far below the principal line, the reflection spectrum shows fringes from the sample slab (Extended Data Fig.~\ref{fig:ed_2}c). A fit to a linear baseline plus a sinusoid of fixed period, \(2.0\)--\(2.9~\mathrm{THz}\) below the principal line, gives a free spectral range of \(\mathrm{FSR}=118.054\pm0.005~\mathrm{GHz}\). For the sample thickness, \(L=500\pm20~\mu\mathrm{m}\), measured with calipers, this gives 
\begin{equation}
n_g=\frac{c}{2L\,\mathrm{FSR}}=2.54\pm0.10,
\end{equation}
where the uncertainty comes almost entirely from the thickness. The fringes measure the group index, \(n_g=n-\lambda\,\mathrm{d}n/\mathrm{d}\lambda\), which differs from the phase index, \(n\), through the dispersion of the material. Here \(n_g-n\) includes both the background dispersion of the oxide, \(\approx0.02\) for \(\mathrm{Y_2O_3}\) at \(1.5~\mu\mathrm{m}\)~\cite{nigara_measurement_1968}, and the dispersion tails of the \(\Erion\) lines. The optical model of Supplementary Information~\ref{si:model} reproduces the measured fringe spacing in this window to 0.1\%, and the difference between the phase and group indices it implies is well below the uncertainty in \(n_g\). The two estimates of \(n_0\), \(2.54\) from the fringes and \(2.52\) from the joint fit (Table~\ref{tab:model}), therefore agree, and we use \(n_0=2.54\) below.
\ssub{Radiative lifetime}{si:index-lifetime}

\begin{figure*}
\centering
\includegraphics[width=0.6\textwidth]{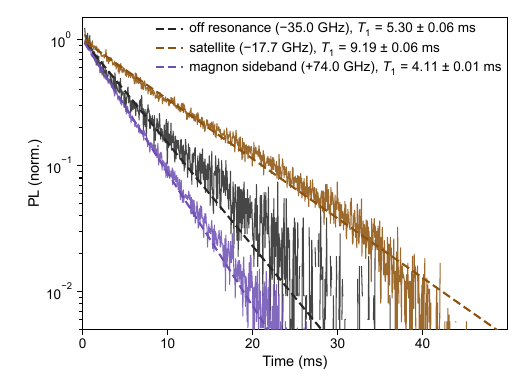}
\caption{\textbf{Representative photoluminescence decays.}
Photoluminescence following excitation off resonance (black, \(-35~\mathrm{GHz}\)), on the \(-17.7~\mathrm{GHz}\) detuned satellite (brown), and within the magnon sideband (purple, \(+74~\mathrm{GHz}\)). The fitted constant background is subtracted and each trace is normalized to its fitted amplitude. Fitted lifetimes are given in the legend along with \(1\sigma\) fit uncertainties. The same fits give the lifetimes in Figs.~\ref{fig:ple_lifetime}e and~\ref{fig:fielddep}b of the main text and Extended Data Table~\ref{edtab:satellites}.}
\label{fig:ed_3}
\end{figure*}

Magnetic-dipole emission rates scale as \(n^3\), without a local-field correction~\cite{dodson_magnetic_2012}. For the free-ion $^4I_{13/2}\to{}^4I_{15/2}$ transition of \(\Erion\), the calculated vacuum emission rate is \(A'_\mathrm{MD}=10.17~\mathrm{s^{-1}}\)~\cite{dodson_magnetic_2012}, so that 
\begin{equation}
T_\mathrm{MD}^{\mathrm{Er_2O_3}}=\frac{1}{A'_\mathrm{MD}\,n_0^3}=6.0\pm0.7~\mathrm{ms},
\end{equation}
where the uncertainty stems from \(n_0\) and does not include the free-ion and crystal-field approximations of the calculated rate. With \(n_{\mathrm{Er{:}Y_2O_3}}=1.89\)~\cite{nigara_measurement_1968}, the same rate gives \(14.6~\mathrm{ms}\), equal to the measured fluorescence lifetime of the \(\Cthreei\) ions in \(\mathrm{Er{:}Y_2O_3}\)~\cite{bottger_optical_2025,reinemer_optical_2003}. Away from the line center and the magnon sideband, we measure \(T_1=5.30\pm0.06~\mathrm{ms}\) (Fig.~\ref{fig:ed_3}). At this detuning (\(-35~\mathrm{GHz}\)), the single-pass optical depth from the optical model (Supplementary Information~\ref{si:model}) is \(0.06\), and the emission lines to the other \(\mathrm{Z}\) levels end on unpopulated states, so radiation trapping is expected to be small. The measured lifetime agrees with \(T_\mathrm{MD}^{\mathrm{Er_2O_3}}\). Since additional decay channels can only shorten \(T_1\), the lifetime bounds \(n\lesssim2.65\), consistent with the index obtained from the fringes (Extended Data Fig.~\ref{fig:ed_2}c). Within the sideband the lifetime drops to \(4.11\pm0.01~\mathrm{ms}\) (Fig.~\ref{fig:ed_3}). In the sideband picture the excitation that remains after the magnon relaxes is an exciton at finite wavevector rather than the \(k\approx0\) exciton of the principal line, so its decay need not match the \(5.30~\mathrm{ms}\) measured away from the line center and the sideband, although we have not identified the channel through which it decays.

\snote{Spin-wave model}{si:spinwave}
We model the ordered state of \(\ErO\) and its magnons in the macrospin approximation and linear spin-wave theory, building on Refs.~\cite{berrington_optical_nodate,maleki_crystal_2025}. We use the model to test whether a magnon spectrum can reproduce the measured sideband and its field dependence (main text Figs.~\ref{fig:ple_lifetime}d and~\ref{fig:fielddep}a). The exchange interactions in \(\ErO\) are not known, so we construct exchange sets that are consistent with the experimental data.

\ssub{Model}{si:spinwave-model}
Each \(\Erion\) ion \(i\) is described by a pseudospin \(\textbf{S}_i\) of length \(S_0=\tfrac12\) for its lowest Kramers doublet, with magnetic moment \(\mu_Bg_i\textbf{S}_i\). We use the \(g\) tensors of dilute \(\mathrm{Er{:}Y_2O_3}\), given as the principal values for the ground (\(\mathrm{Z_1}\)) and excited (\(\mathrm{Y_1}\)) doublets. For \(\Cthreei\), \(g_\perp=3.3\) and \(g_\parallel=12.2\) in \(\mathrm{Z_1}\) and \(g_\perp=0.01\) and \(g_\parallel=13.8\) in \(\mathrm{Y_1}\), with \(g_\parallel\) along the threefold axis~\cite{bottger_optical_2025}, and \(g_\perp\) for \(\mathrm{Z_1}\) from EPR, as listed in Ref.~\cite{dean_spectroscopy_1972}, and for \(\mathrm{Y_1}\) from Ref.~\cite{gupta_dual_2025}. For \(\Ctwo\), \((g_x,g_y,g_z)=(1.60,4.71,11.93)\) in \(\mathrm{Z_1}\) and \((1.08,4.36,10.07)\) in \(\mathrm{Y_1}\), with the axes tipped by \(2.06^\circ\) and \(-11.7^\circ\) about the twofold axis~\cite{bottger_optical_2024}. The cubic cell, with edge \(a=10.55\)~\AA, contains 32 magnetic ions, 8 on \(\Cthreei\) and 24 on \(\Ctwo\) sites. They interact through the magnetic dipole interaction and through exchange,
\begin{equation}
H=\tfrac12\sum_{i\neq j}\textbf{S}^T_iK_{ij}\textbf{S}_j-\mu_B\sum_j \textbf{B}^Tg_j\textbf{S}_j,\,\,\,\,\,\,\,\,\,\,K_{ij}=g_i^TW_{ij}g_j,\,\,\,\,\,\,\,\,\,\,\,\,\,W_{ij}=\frac{X_{ij}}{g_L^2}+\frac{\mu_0\mu_B^2}{4\pi}\frac{\textbf{1}-3\hat{\textbf{r}}_{ij}\hat{\textbf{r}}_{ij}^T}{r^3_{ij}},
\label{eq:spinny}
\end{equation}
where \(\textbf{B}\) is the applied field, \(\textbf{r}_{ij}=r_{ij}\hat{\textbf{r}}_{ij}\) is the vector from ion \(i\) to ion \(j\), \(g_L=6/5\) is the Land\'e factor, and \(X_{ij}\) is the exchange tensor between the total angular momenta of the two ions, projected onto the ground doublets~\cite{maleki_crystal_2025}. Exchange between ions with unquenched orbital moments is in general anisotropic, with symmetric anisotropic and Dzyaloshinskii--Moriya parts that can be as large as the isotropic part~\cite{levy_anisotropy_1969,iwahara_exchange_2015,savary_order_2012}, and the Dzyaloshinskii--Moriya part is allowed unless an inversion center lies at the bond midpoint~\cite{dzyaloshinsky_thermodynamic_1958,moriya_anisotropic_1960}. We allow every exchange tensor permitted by the \(Ia\bar3\) space group on bonds up to \(5.45\)~\AA. These bonds form 8 symmetry classes with 59 parameters, 42 symmetric and 17 antisymmetric. The dipolar sum runs over a sphere of radius \(100\)~\AA{} for the classical energy, and is evaluated by Ewald summation, with the shape term of a sphere at \(\textbf{k}=0\), for the magnons. The model therefore describes a spherical sample. On our plate, with an in-plane demagnetizing factor of \(0.082\)~\cite{aharoni_demagnetizing_1998}, the same state is reached at an applied field lower by less than \(45~\mathrm{mT}\) up to \(0.4~\mathrm{T}\), and the reorientation of the set in Extended Data Fig.~\ref{fig:ed_mag}, between \(0.415\) and \(0.65~\mathrm{T}\) in the model, maps to \(0.36\)--\(0.48~\mathrm{T}\), where the offset is larger because the magnetization rises steeply through the reorientation.

\ssub{Ordered state and magnons}{si:spinwave-magnons}
In the macrospin approximation all images of an ion under translations of the cubic cell carry the same spin, so the ordered state is described by the 32 spin directions \(\hat{\textbf{s}}_A\) of the cell, labeled by \(A\). We impose the structure of Ref.~\cite{moon_magnetic_1968} and check that it is a stable minimum of equation~(\ref{eq:spinny}). Magnons are calculated in linear spin-wave theory about this state. Each spin is tilted by a small transverse displacement \(\boldsymbol{\xi}_A\) with two components, and to second order the energy is quadratic in the 64 components of \(\boldsymbol{\xi}\). In Fourier space this defines a \(64\times64\) Hermitian stiffness matrix \(\mathsf M(\textbf{k})\), which combines the local field on each spin with the Fourier transform of the couplings \(K_{ij}\). The spins precess about their local fields according to the undamped Landau--Lifshitz equation, which for each wavevector \(\textbf{k}\) gives
\begin{equation}
\hbar\dot{\boldsymbol{\xi}}(\textbf{k})=S_0\,\mathcal{J}\,\mathsf M(\textbf{k})\boldsymbol{\xi}(\textbf{k}),\,\,\,\,\,\,\,\,\, \mathcal{J}=\mathbf{1}_{32}\otimes\begin{pmatrix}0&1\\-1&0\end{pmatrix}.
\end{equation}
We solve this eigenproblem through a Cholesky factorization of \(\mathsf M(\textbf{k})\)~\cite{colpa_diagonalization_1978,toth_linear_2015}, which gives 32 magnon branches with frequencies \(\nu_n(\textbf{k})=\omega_n(\textbf{k})/2\pi\). The factorization exists only if \(\mathsf M(\textbf{k})\) is positive definite, which is a condition for a stable state.

\ssub{Magnon sideband}{si:spinwave-sideband}
A magnon sideband arises when an optical excitation of a \(\Cthreei\) ion, a localized exciton, is accompanied by the creation or annihilation of magnons. In the model, the excitation replaces the ground-state \(g\) tensor of the \(\Cthreei\) ion by that of the excited doublet, \(g_\perp=0.01\) and \(g_\parallel=13.8\), and so changes its couplings \(K_{ij}\) to all other ions. We assume that the excited doublet keeps the local axis of the ground doublet and that the bare couplings \(W_{ij}\) are unchanged. To first order in the tilts, the excitation exerts a transverse force on the surrounding spins, which couples it to the magnon mode \(n\) at wavevector \(\textbf{k}\) with a coupling energy \(V_n(\textbf{k})\). We treat the exciton band as flat on the scale of the magnon frequencies and the transition moment as independent of the tilts (the Condon approximation). To the lowest order in \(V\), the absorption is then~\cite{loudon_theory_1968}
\begin{equation}
A(\nu)\simeq \delta(\nu-\nu_\mathrm{ZPL})+\frac{1}{N_c}\sum_{n\textbf{k}}\frac{|V_n(\textbf{k})|^2}{(\hbar\omega_n(\textbf{k}))^2}[(\bar n_n(\textbf{k})+1)\delta(\nu-\nu_\mathrm{ZPL}-\nu_n(\textbf{k}))+\bar n_n(\textbf{k})\delta(\nu-\nu_\mathrm{ZPL}+\nu_n(\textbf{k}))],
\end{equation}
where \(N_c\) is the number of cubic cells, \(\bar n_n(\textbf{k})\) is the thermal magnon occupation, and \(\nu_\mathrm{ZPL}\) is the principal line, which the excitation shifts through the static change of its energy and the relaxation of the surrounding spins. The first term in the bracket is the Stokes sideband, from magnon creation, and the second is the anti-Stokes sideband, from the annihilation of a thermally populated magnon. At \(7~\mathrm{mK}\) only the Stokes term contributes. The coupling weights the branches but does not move them, so we compare the measured sideband with the bare magnon density of states shown in Extended Data Fig.~\ref{fig:ed_mag}. The shift of the principal line with field, at most \(4.5~\mathrm{GHz}\) over this range (Supplementary Information~\ref{si:ysplit-summary}), does not change the position of the sideband relative to the line and is neglected.

\ssub{Applied field and polycrystalline average}{si:spinwave-field}
In applied field we raise the field in steps of at most \(5~\mathrm{mT}\) and relax the previous state to the nearest stable state, as in a field sweep, rather than to the global minimum. A state is accepted if every spin lies along its local field and \(\mathsf M(\textbf{k})\) is positive definite on a set of test wavevectors. If not, we perturb the state along its softest mode or by small random tilts and relax again. We flag a change of the ordered state when any spin rotates by more than \(15^\circ\) within one field step. Beyond that point the followed state depends on the field history and may lie far from the true ordered state, so the maps of Extended Data Fig.~\ref{fig:ed_mag} end at the first such change. For the polycrystalline sample, we repeat the calculation for 30 field directions at each field magnitude and average the spectra.

\begin{table}[h]
\caption{\textbf{Exchange set used in Extended Data Fig.~\ref{fig:ed_mag}.}
Exchange tensor \(X\) of one representative bond in each of the 8 symmetry classes within 5.45~\AA, in cubic axes and in \(\mu\)eV, with the convention of equation~(\ref{eq:spinny}), in which positive isotropic exchange is antiferromagnetic. \(\boldsymbol\delta\) is the displacement from the first ion to the second. The first ion is either the \(\Cthreei\) ion at the origin, whose threefold axis is along [111], or the \(\Ctwo\) ion at \((0.283,0,\tfrac14)\) in units of the cell edge, whose twofold axis is along \(x\). The symmetric part of \(X\) is \(S\), and the antisymmetric part is given by \(\mathbf D\), with \(X_{\alpha\beta}-X_{\beta\alpha}=2\epsilon_{\alpha\beta\gamma}D_\gamma\). The tensors of the other bonds in each class follow from the \(Ia\bar3\) symmetry, and \(X_{ji}=X_{ij}^{T}\). This is one of the 21 sets selected in this section. The data do not determine the exchange uniquely, and these values are not measured exchange constants.}
\label{tab:exchange}
\begin{ruledtabular}
\begin{tabular}{cccc rrrrrr rrr}
Bond & Ions & \(r\) (\AA) & \(\boldsymbol\delta\) (\AA) & \(S_{xx}\) & \(S_{yy}\) & \(S_{zz}\) & \(S_{xy}\) & \(S_{xz}\) & \(S_{yz}\) & \(D_x\) & \(D_y\) & \(D_z\) \\
\hline
1 & $\Cthreei$--$\Ctwo$ & 3.493 & (2.290, 0, $-$2.638) & $-$0.96 & $-$2.61 & $-$1.44 & 2.02 & $-$0.93 & $-$0.23 & 0.98 & 0.74 & $-$1.48 \\
2 & $\Ctwo$--$\Ctwo$ & 3.510 & ($-$0.348, 2.290, 2.638) & 0.64 & 1.77 & 0.17 & $-$0.66 & $-$2.59 & $-$0.21 & $-$1.38 & $-$1.40 & 0.13 \\
3 & $\Cthreei$--$\Ctwo$ & 3.984 & ($-$2.985, 0, $-$2.638) & $-$2.43 & $-$0.93 & $-$2.42 & 0.84 & 0.46 & 0.71 & 1.82 & 1.88 & $-$1.53 \\
4 & $\Ctwo$--$\Ctwo$ & 3.999 & ($-$0.348, 2.985, $-$2.638) & $-$1.04 & $-$2.15 & 0.81 & 0.83 & 1.91 & 0.42 & $-$1.97 & $-$0.76 & $-$1.44 \\
5 & $\Cthreei$--$\Cthreei$ & 5.275 & (0, 0, $-$5.275) & $-$0.58 & 0.06 & $-$0.35 & 0 & 0 & 0.13 & 0 & 0.11 & 0.31 \\
6 & $\Ctwo$--$\Ctwo$ & 5.275 & ($-$5.275, 0, 0) & $-$0.26 & $-$0.74 & $-$0.30 & 0 & 0 & 0.12 & $-$0.16 & 0 & 0 \\
7 & $\Ctwo$--$\Ctwo$ & 5.321 & ($-$0.695, $-$5.275, 0) & $-$0.02 & 0.21 & 0.35 & 0 & 0.44 & 0.51 & 0 & 0 & 0 \\
8 & $\Ctwo$--$\Ctwo$ & 5.321 & ($-$0.695, 0, $-$5.275) & 0.66 & $-$0.73 & $-$0.42 & 0 & 0.05 & 0 & $-$0.07 & 0 & 0.37 \\
\end{tabular}
\end{ruledtabular}
\end{table}

\ssub{Exchange sets}{si:spinwave-sets}
We sample the 59 exchange parameters uniformly in an orthonormal basis of the allowed tensors, with half-widths of \(0.5\) to \(2~\mu\mathrm{eV}\) and smaller ranges for the \(5.3\)~\AA{} bonds. Three combinations of the parameters of each draw are then adjusted to meet conditions (i) and (ii) below. At zero field, a set must satisfy three conditions: (i) the \(\Cthreei\)-like modes lie at the measured ground-state splitting of \(210\pm5~\mathrm{GHz}\)~\cite{dean_spectroscopy_1972}, (ii) the \(\Ctwo\)-like band reproduces the sideband, with its onset at \(63.3\pm0.5~\mathrm{GHz}\), its upper edge at \(95\pm1~\mathrm{GHz}\), and no modes below it, and (iii) the exchange favors the structure of Ref.~\cite{moon_magnetic_1968}, in that mean-field theory orders the paramagnet at \(\textbf{k}=0\) into a pattern that overlaps this structure by at least \(0.8\). In applied field, the onset of the sideband must lie at \(55.9\pm2.5\), \(44.6\pm2.5\), \(29\pm4\), and \(16\pm4~\mathrm{GHz}\) for \(0.1, 0.2, 0.3,\) and \(0.4~\mathrm{T}\), and the largest step of the direction-averaged magnetization, which marks a reorientation, must fall between \(0.4\) and \(0.7~\mathrm{T}\). Of 7039 draws, 400 pass the zero-field conditions and 23 also pass the field conditions. For 21 of these, 24 simulated-annealing runs find no state below the structure of Ref.~\cite{moon_magnetic_1968}. Without the field conditions, the 400 sets already soften with field, with median onsets of \(59.9\), \(50.8\), \(39.0\), and \(26.5~\mathrm{GHz}\)  at \(0.1, 0.2, 0.3,\) and \(0.4~\mathrm{T}\) and a median first reorientation at \(0.49~\mathrm{T}\). Extended Data Fig.~\ref{fig:ed_mag} shows one of the 21 sets, and Table~\ref{tab:exchange} lists its exchange tensors. For this set, mean-field theory orders the paramagnet at \(3.05~\mathrm{K}\), compared with the measured \(T_N=3.4~\mathrm{K}\). The data do not determine the exchange uniquely, so these sets demonstrate that the model can reproduce the measured spectrum rather than determine the exchange constants.

\snote{Photon echoes}{si:echoes}

\begin{figure*}
\centering
\includegraphics[width=\textwidth]{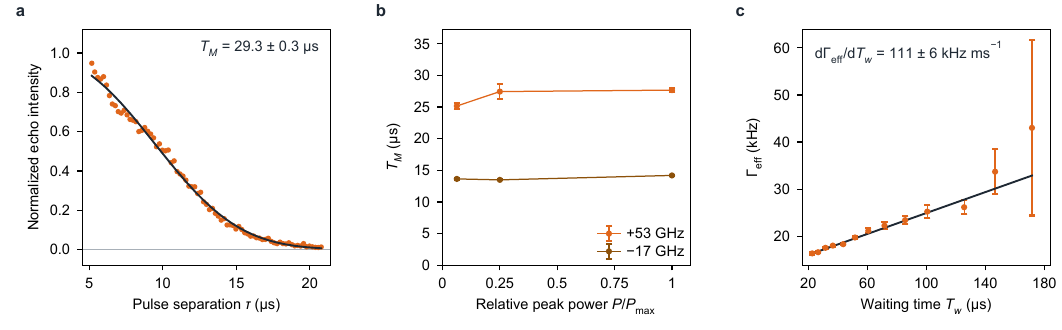}
\caption{\textbf{Photon-echo characterization of the satellite transitions.}
\textbf{a},~Two-pulse photon echo on the \(+53~\mathrm{GHz}\) satellite at zero applied field. The echo decay is fitted to \(I(\tau)=I_0\exp[-2(2\tau/T_M)^x]+I_{\mathrm{bg}}\) where \(\tau\) is the separation between pulse centers.
\textbf{b},~\(T_M\) versus peak pulse power at fixed pulse area for the \(+53~\mathrm{GHz}\) and \(-17~\mathrm{GHz}\) satellites, with second-pulse durations of \(0.4,~0.8,\) and \(1.6~\mu \mathrm{s}\) at peak powers of \(\approx350,88,\) and \(22~\mu\mathrm{W}\). Since \(T_M\) does not decrease with increasing peak power, instantaneous spectral diffusion is not dominant in this power range. This holds for both the \(+53~\mathrm{GHz}\) satellite and the higher optical depth \(-17~\mathrm{GHz}\) satellite.
\textbf{c},~Effective homogeneous linewidth \(\Gamma_{\mathrm{eff}}=1/(\pi T_M)\) from three-pulse echoes on the \(+53~\mathrm{GHz}\) satellite versus waiting time \(T_w\). The line is a linear fit with slope \(111\pm6~\mathrm{kHz/ms}\). No saturation is visible up to \(T_w=172~\mu \mathrm{s}\). Error bars in \textbf{b},\textbf{c} are 1\(\sigma\) fit uncertainties.
}
\label{fig:ed_5}
\end{figure*}

\ssub{Echo analysis}{si:echoes-analysis} 
For each pulse separation, the echo intensity is the maximum count within \(\pm1.5t_\pi\)(\(t_\pi\)is the $\pi$ pulse width)  of the expected echo time (\(\pm1.5t_{\pi/2}\) for three-pulse echoes). Decays are fitted to
\begin{equation}
I(\tau)=I_0\exp\!\left[-2\left(\frac{2\tau}{T_M}\right)^{x}\right]+I_\mathrm{bg},
\label{eq:echo}
\end{equation}
with all four parameters free. At the shortest pulse separations, leakage of the second pulse and the subsequent recovery of the detector overlap the echo, and these points are excluded. The fitted stretch factors lie between \(1.5\) and \(3\). We report \(T_M\) and do not interpret \(x\) beyond the non-exponential form of the decays. Fig.~\ref{fig:ed_5}a shows a representative decay on the \(+53~\mathrm{GHz}\) satellite at zero field, together with its fit. Crosses in Fig.~\ref{fig:coherence}a of the main text mark positions with no measurable echo, where the echo decayed too quickly to be fitted, either before the shortest usable pulse separation or within too few pulse separations for the fit to converge. The shortest usable pulse separation, \(\approx3.6~\mu\mathrm{s}\), limits the largest linewidth we can extract. Values approaching this limit, such as the highest-temperature points in Fig.~\ref{fig:coherence}b of the main text and Fig.~\ref{fig:ed_5}c, carry correspondingly large uncertainties.

\ssub{Instantaneous spectral diffusion}{si:echoes-isd}
Figure~\ref{fig:ed_5}b shows \(T_M\) at fixed pulse area for peak powers of \(\approx350,88,\) and \(22~\mu\mathrm{W}\), with second-pulse durations of \(0.4,~0.8,\) and \(1.6~\mu \mathrm{s}\). Over this range the excitation bandwidth, and with it the number of excited ions, changes by a factor of four. Instantaneous spectral diffusion would therefore shorten \(T_M\) at high power. Instead, \(T_M\) is longest at the highest power on both satellites. At the lowest power, \(T_M\) is \(9\%\) (\(+53~\mathrm{GHz}\)) and \(4\%\) (\(-17~\mathrm{GHz}\)) shorter than at the highest, more than the \(\approx2\%\) run-to-run reproducibility (Methods). We have not identified the origin of this reduction. The other measurements in this work use the same peak power as the highest-power point of this test, but longer second pulses of \(1.3\)--\(1.5~\mu\mathrm{s}\) (Methods). These pulses have about \(3.5\) times the area of the highest-power test pulses but give longer \(T_M\), \(29.3~\mu\mathrm{s}\) for the \(+53~\mathrm{GHz}\) satellite and \(16.1~\mu\mathrm{s}\) for the \(-17~\mathrm{GHz}\) satellite (Fig.~\ref{fig:ed_5}a, Extended Data Table~\ref{edtab:satellites}), so instantaneous spectral diffusion does not limit the reported values either.

\ssub{Three-pulse echoes}{si:echoes-threepulse}
Figure~\ref{fig:ed_5}c shows the effective linewidth \(\Gamma_\mathrm{eff}=1/(\pi T_M)\) from three-pulse echoes on the \(+53~\mathrm{GHz}\) satellite as a function of waiting time \(T_w\), with \(T_M\) from fits of equation~(\ref{eq:echo}). It grows linearly, by \(111\pm6~\mathrm{kHz\,ms^{-1}}\), up to the longest waiting time of \(172~\mu\mathrm{s}\). In the spectral diffusion model of Ref.~\cite{bottger_optical_2006}, the linewidth parameter grows as \(\frac12\Gamma_\mathrm{SD}RT_w\) for \(RT_w\ll1\). Our \(\Gamma_\mathrm{eff}\) comes from free stretched fits and has not been shown to equal that parameter, so we report the measured growth rate rather than \(\Gamma_\mathrm{SD}R\). Over the measured range, a logarithmic growth, as expected for a broad distribution of two-level fluctuators~\cite{kunkel_dephasing_2016,fukumori_subkilohertz_2020}, describes the data less well than a linear one, although this does not exclude a broad distribution of fluctuation rates.

\ssub{Nuclear spins}{si:echoes-nuclear} 
Apart from \(^{17}\mathrm{O}\) (\(0.04\%\)), the only nuclear spin in \(\ErO\) is \(^{167}\mathrm{Er}\) (\(22.9\%\), \(I=7/2\), \(\mu=-0.564\,\mu_N\)). A nuclear flip changes \(m_I\) by \(\pm1\) and the nuclear moment by \(g_I\mu_N=|\mu|/I\)~\cite{stone_table}. For the bare nuclear moment, this changes the dipolar field at an ion a distance \(r\) away by at most
\begin{equation}
\delta B_\mathrm{max}(r)=\frac{\mu_0}{4\pi}\,\frac{2\,g_I\mu_N}{r^3}.
\end{equation}
The hyperfine interaction also changes the ion's own \(4f\) magnetization with the nuclear state, through admixture of excited crystal-field states, which can enlarge this field~\cite{abragam_enhanced_1983}. The nearest Er neighbors of a \(\Cthreei\) ion are six \(\Ctwo\) ions at \(3.49\)~\AA, six further \(\Ctwo\) ions at  \(3.98\)~\AA, and six \(\Cthreei\) ions at \(5.28\)~\AA, for which \(\delta B_\mathrm{max}=3.8\), \(2.6\), and \(1.1~\mu\mathrm{T}\). For a random distribution of \(^{167}\mathrm{Er}\) at natural abundance, a \(\Cthreei\) ion has an average \(1.4\) nuclear spins among its six nearest neighbors. \(79\%\) of \(\Cthreei\) ions have at least one nuclear spin in this shell, and \(96\%\) have at least one within the first two shells. These numbers give the prevalence and bare field scale of the nuclear environment, not its fluctuation rate or its contribution to the measured dephasing.

\snote{Sample temperature and thermally activated broadening}{si:temperature}

\begin{figure*}[t]
\centering
\includegraphics[width=\textwidth]{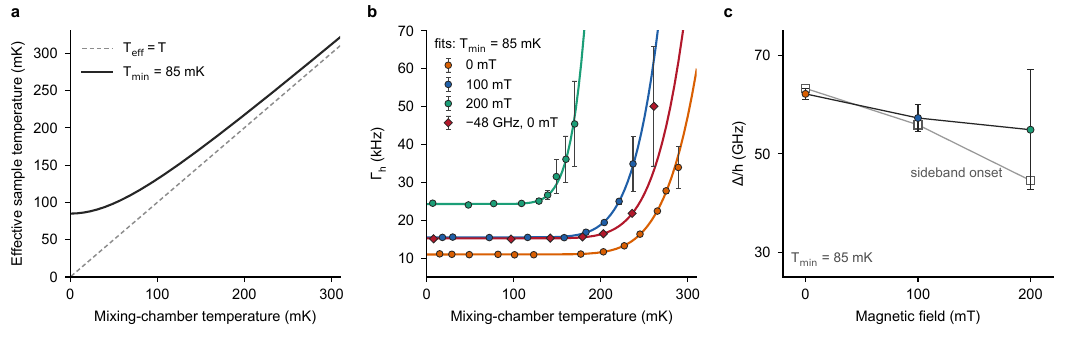}
\caption{\textbf{Thermally activated broadening with a sample-temperature saturation.}
\textbf{a}, Effective sample temperature $T_\mathrm{eff}$ (equation~(\ref{eq:Teff})) for \(T_\mathrm{min} = 85~\mathrm{mK}\) (solid) versus mixing-chamber temperature. The dashed line marks \(T_\mathrm{eff} = T\).
\textbf{b}, \(\Gamma_h\) versus mixing-chamber temperature for the \(+53~\mathrm{GHz}\) satellite at \(0\), \(100\), and \(200~\mathrm{mT}\) and the \(-48~\mathrm{GHz}\) satellite at \(0~\mathrm{mT}\), with independent fits of equation~(\ref{eq:temp_fit}) of the main text using \(T_\mathrm{eff}\) with \(T_\mathrm{min} = 85~\mathrm{mK}\). Fits with \(T_\mathrm{min} = 0\) (main text Fig.~\ref{fig:coherence}b) are indistinguishable on this scale.
\textbf{c}, \(\Delta/h\) of the \(+53~\mathrm{GHz}\) satellite from the fits in \textbf{b} (filled circles) and the onset of the magnon sideband (open squares), as in main text Fig.~\ref{fig:coherence}c, which shows the same quantities for \(T_\mathrm{min} = 0\). Lines join the points. Values for the \(-48~\mathrm{GHz}\) satellite are given in Table~\ref{tab:temps}. Error bars are \(1\sigma\) fit uncertainties for \(\Delta/h\) and half the width of the lifetime edge for the onset.}
\label{fig:S_temp}
\end{figure*}
All temperatures in this work are measured at the mixing chamber. At millikelvin temperatures, the temperature of an optically probed sample is generally higher than that of the stage, because of finite thermal boundary conductance and optical heating. In Ref.~\cite{gupta_robust_2023}, for example, spin-polarization thermometry gave \(26~\mathrm{mK}\) at a stage temperature of \(7.5~\mathrm{mK}\), and in Ref.~\cite{Kukharchyk2021} the effective temperature of an \(\mathrm{Er{:}Y_2SiO_5}\) crystal saturated at \(74\pm9~\mathrm{mK}\). The thermally activated broadening cannot serve as a thermometer at these temperatures, since it vanishes into the low-temperature plateau below \(\approx150~\mathrm{mK}\). We therefore describe the sample temperature with the empirical saturation of Ref.~\cite{Kukharchyk2021},
\begin{equation}
\label{eq:Teff}
T_\mathrm{eff}=\sqrt{T^2+T_\mathrm{min}^2},
\end{equation}
where \(T_\mathrm{min}\) is the sample's saturation temperature, and \(T\) is the mixing-chamber temperature.

The temperature series are described equally well for any \(T_\mathrm{min}\) between \(0\) and about \(140~\mathrm{mK}\), so they do not fix the sample temperature by themselves. We use \(T_\mathrm{min}=85~\mathrm{mK}\), comparable to the value found in Ref.~\cite{Kukharchyk2021} and close to the range set by the loss of echoes at intermediate fields (see below), and show the corresponding \(T_\mathrm{eff}\) in Fig.~\ref{fig:S_temp}a. 

With this correction, the activation energies of the \(+53~\mathrm{GHz}\) satellite at \(0\) and \(100~\mathrm{mT}\) agree with the sideband onset within their uncertainties rather than lying about \(10~\mathrm{GHz}\) below it, and the \(-48~\mathrm{GHz}\) satellite again gives a value close to that of the \(+53~\mathrm{GHz}\) satellite at zero field (Fig.~\ref{fig:S_temp}b,c and Table~\ref{tab:temps}). The decrease of \(\Delta\) with field is unchanged, and the prefactors increase to \(\Gamma_\Delta\approx0.5\)--\(1~\mathrm{GHz}\). 

\begin{figure}[t]
\centering
\includegraphics[width=\columnwidth]{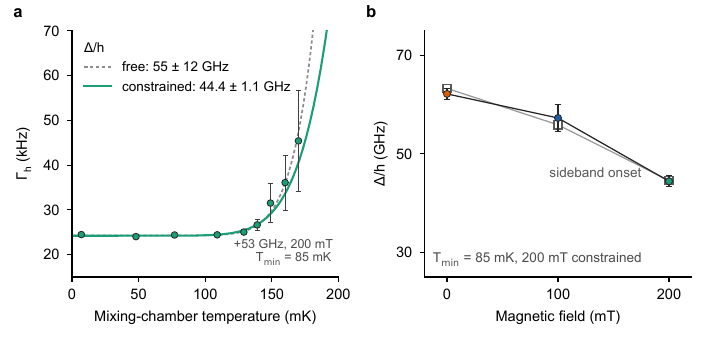}
\caption{\textbf{Activation energy at \(200~\mathrm{mT}\) with a constrained prefactor.}
\textbf{a}, \(\Gamma_h\) of the \(+53~\mathrm{GHz}\) satellite at \(200~\mathrm{mT}\) for \(T_\mathrm{min} = 85~\mathrm{mK}\), with the independent fit (dashed) and the fit with \(\Gamma_\Delta/\Gamma_0\) constrained to the weighted mean of the other three series (solid).
\textbf{b}, As Fig.~\ref{fig:S_temp}c, with the \(200~\mathrm{mT}\) value from the constrained fit (filled circles) and the sideband onset (open squares), for \(T_\mathrm{min} = 85~\mathrm{mK}\). Lines join the points. With \(T_\mathrm{min} = 0\), the constrained fit gives \(\Delta/h = 34.1 \pm 0.9~\mathrm{GHz}\) at \(200~\mathrm{mT}\) (Table~\ref{tab:temps}). Error bars as in Fig.~\ref{fig:S_temp}c.}
\label{fig:S_constrained}
\end{figure}

The \(200~\mathrm{mT}\) value is consistent with the onset but has a large uncertainty. At this field the activated rise spans only a factor of two before the echo is lost, and its points carry large error bars, so \(\Gamma_\Delta\) is unconstrained by the fit. Ref.~\cite{hiraishi_long_2025} found \(\Gamma_\Delta/\Gamma_0\) to be similar for transitions of different magnetic sensitivity, and the other three series here also give similar values of this ratio (Table~\ref{tab:temps}). We therefore constrain \(\Gamma_\Delta/\Gamma_0\) at \(200~\mathrm{mT}\) to the weighted mean of these three values within its uncertainty. The constrained fit describes the \(200~\mathrm{mT}\) data as well as the unconstrained one (Fig.~\ref{fig:S_constrained}a), and its activation energy coincides with the sideband onset (Fig.~\ref{fig:S_constrained}b). Without the temperature correction, the same procedure gives a value about \(10~\mathrm{GHz}\) below the onset, as at the other fields.

The loss of echoes at \(400\)--\(800~\mathrm{mT}\) gives a lower bound on \(T_\mathrm{min}\) that does not depend on the sideband onset. At these fields the lowest magnon branches lie at \(E/h\approx15\)--\(20~\mathrm{GHz}\) (main text Fig.~\ref{fig:fielddep}c,d), and their thermal population adds \(\Gamma_\Delta\exp(-E/k_BT_\mathrm{eff})\) to the linewidth at base temperature. The largest linewidths we extract are about \(45~\mathrm{kHz}\) (Fig.~\ref{fig:S_temp}b and Supplementary Information~\ref{si:echoes-analysis}), so the echoes are lost once this term exceeds roughly \(20\)--\(40~\mathrm{kHz}\) above the low-temperature plateau. For each \(T_\mathrm{min}\) we refit the \(-48~\mathrm{GHz}\) series and the \(+53~\mathrm{GHz}\) series at \(0\) and \(100~\mathrm{mT}\) and take \(\Gamma_\Delta/\Gamma_0\) as the weighted mean of the three, as for the constrained fit at \(200~\mathrm{mT}\). With \(\Gamma_0\) set to the plateau linewidths at \(200~\mathrm{mT}\), the highest field before echoes are lost, echo loss requires \(T_\mathrm{min}\gtrsim70~\mathrm{mK}\) if the lowest branch lies at \(15~\mathrm{GHz}\) and \(T_\mathrm{min}\gtrsim90~\mathrm{mK}\) if the lowest branch lies at \(20~\mathrm{GHz}\). The activation energies of the same three series agree with the sideband onset within twice their combined uncertainties for \(T_\mathrm{min}=80\)--\(100~\mathrm{mK}\), so a single saturation temperature near \(85\)--\(95~\mathrm{mK}\) accounts for both the offset between \(\Delta\) and the onset and for the loss of echoes at intermediate fields. This assumes that \(\Gamma_\Delta/\Gamma_0\) is similar at intermediate fields to its value at lower ones, as found in Ref.~\cite{hiraishi_long_2025} and for the three series here (Table~\ref{tab:temps}). The form of equation~(\ref{eq:Teff}) is empirical, and this analysis does not determine the actual sample temperature. At \(300~\mathrm{mT}\), where the onset is still \(29\pm4~\mathrm{GHz}\) (Supplementary Information~\ref{si:spinwave-sets}), thermal magnons add less than \(10~\mathrm{kHz}\), so the first loss of echoes there has an additional source, which we have not identified.

\begin{table}[t]
\caption{\textbf{Thermally activated broadening.} Fits of equation~(\ref{eq:temp_fit}) of the main text with \(T\) replaced by \(T_\mathrm{eff}\) (equation~(\ref{eq:Teff})), for \(T_\mathrm{min} = 0\) (mixing-chamber temperature) and \(T_\mathrm{min} = 85~\mathrm{mK}\). Uncertainties are \(1\sigma\) fit uncertainties. At \(200~\mathrm{mT}\), \(\Gamma_\Delta\) is not constrained by the data. \(^\dagger\), fit with \(\Gamma_\Delta/\Gamma_0\) constrained to the weighted mean of the other three series (see text).}
\label{tab:temps}
\begin{tabular}{ccccccc}
\hline\hline
$T_\mathrm{min}$ & Satellite & $B$ & $\Gamma_0$ & $\Gamma_\Delta$ & $\Gamma_\Delta/\Gamma_0$ & $\Delta/h$ \\
(mK) & (GHz) & (mT) & (kHz) & (MHz) & ($10^3$) & (GHz) \\
\hline
0 & $-48$ & 0 & 15.19 $\pm$ 0.03 & 160 $\pm$ 53 & 10.5 $\pm$ 3.4 & 49.7 $\pm$ 1.5 \\
 & $+53$ & 0 & 10.95 $\pm$ 0.02 & 159 $\pm$ 27 & 14.5 $\pm$ 2.4 & 52.6 $\pm$ 0.9 \\
 & $+53$ & 100 & 15.44 $\pm$ 0.04 & 136 $\pm$ 71 & 8.8 $\pm$ 4.6 & 44.2 $\pm$ 2.2 \\
 & $+53$ & 200 & 24.27 $\pm$ 0.19 & 600 $\pm$ 1500 & 24 $\pm$ 62 & 36 $\pm$ 8 \\
 & $+53$ & 200$^\dagger$ & 24.26 $\pm$ 0.18 & 320 $\pm$ 46 & 13.2 $\pm$ 1.9 & 34.1 $\pm$ 0.9 \\
\hline
85 & $-48$ & 0 & 15.18 $\pm$ 0.03 & 810 $\pm$ 300 & 53 $\pm$ 20 & 61.3 $\pm$ 1.9 \\
 & $+53$ & 0 & 10.94 $\pm$ 0.02 & 526 $\pm$ 98 & 48.0 $\pm$ 8.9 & 62.2 $\pm$ 1.0 \\
 & $+53$ & 100 & 15.44 $\pm$ 0.04 & 1050 $\pm$ 640 & 68 $\pm$ 41 & 57.3 $\pm$ 2.8 \\
 & $+53$ & 200 & 24.26 $\pm$ 0.19 & 24000 $\pm$ 82000 & 1000 $\pm$ 3400 & 55 $\pm$ 12 \\
 & $+53$ & 200$^\dagger$ & 24.21 $\pm$ 0.19 & 1220 $\pm$ 200 & 50.4 $\pm$ 8.1 & 44.4 $\pm$ 1.1 \\
\hline\hline
\end{tabular}
\end{table}

\snote{Ion--ion interactions}{si:interactions}
We model the satellite doublets (Fig.~\ref{fig:defect}b of the main text, Extended Data Fig.~\ref{fig:ed_6}e) as a coupled two-level system in the excited manifold, probed from a common ground state. This is a model assumption, since the line positions alone do not fix the level structure. It is natural for a pair, because excitation transfer couples only the singly excited states, and the pair ground state \(\ket{g_1g_2}\) is nondegenerate if the perturbed ions retain host-like ground-state splittings of about \(210~\mathrm{GHz}\). This section gives estimates for the two pictures discussed in the main text.
\ssub{Excitation transfer between an ion pair}{si:interactions-transfer}
The transition magnetic moment follows from the oscillator strength of the principal line, \(f=2m\omega_0|\mu_{eg}|^2/(3\hbar e^2c^2)\), which gives \(|\mu_{eg}|\approx0.39\mu_B\) for \(f=4.0\times10^{-8}\) (Supplementary Information~\ref{si:model}). Two ions at separation \(r\) couple through 
\begin{equation}
J=\frac{\mu_0}{4\pi h}\frac{|\mu_{eg}|^2}{r^3}A,\,\,\,\,\,\,\,|A|\leq2,
\end{equation}
where \(A\) is the angular factor. At the nearest \(\Cthreei\)--\(\Cthreei\) separation, \(5.28\)~\AA, this gives \(J\lesssim27~\mathrm{MHz}\), about eight times smaller than \(\delta/2\approx220~\mathrm{MHz}\) for the \(+53~\mathrm{GHz}\) satellite, assuming the perturbed ions have transition moments comparable to those of the principal line. A defect that breaks the inversion symmetry of a neighboring \(\Cthreei\) site admixes a forced electric-dipole moment, and \(|d_{eg}|\approx0.01~\mathrm{D}\) between unscreened point dipoles would provide \(220~\mathrm{MHz}\) for the most favorable angular factor, \(|A|=2\). Exchange can also transfer the excitation. Between rare-earth ions it is anisotropic, and the transfer element on a given bond is not fixed by the exchange contributions to the bulk splittings, of order \(50~\mathrm{GHz}\) in \(\ErO\)~(Supplementary Information~\ref{si:ysplit-dipolar}). Exchange-mediated transfer of a few hundred megahertz therefore remains plausible.
\ssub{Pair geometry}{si:interactions-pair}
 For applied fields much smaller than the internal field, the principal line of ion \(i\) shifts by \(-s_0(\mathbf{\hat{B}}\cdot\mathbf{\hat{m}}_i)B\), where \(\mathbf{\hat{m}}_i\) is the direction of its ordered moment and \(s_0=\mu_B(g_\parallel^\mathrm{Y_1}-g_\parallel^\mathrm{Z_1})/2h\approx11.2~\mathrm{GHz/T}\) for the \(g\) values of \(\mathrm{Er{:}Y_2O_3}\) (Supplementary Information~\ref{si:ysplit-summary}). Two degenerate ions coupled by \(J\) then give
\begin{equation}
\label{eq:shifty}
\nu_\pm
=\bar\nu_0+\alpha B\pm\frac12\sqrt{\kappa^2B^2+4J^2},\,\,\,\,\,\,\kappa=s_0\mathbf{\hat{B}}\cdot(\mathbf{\hat{m}}_2-\mathbf{\hat{m}}_1),\,\,\,\,\,\,\alpha=-\frac12s_0\mathbf{\hat{B}}\cdot(\mathbf{\hat{m}}_1+\mathbf{\hat{m}}_2),\end{equation}
which reproduces equation~(\ref{eq:hyperbola}) of the main text with \(\delta=2|J|\) and \(\alpha=0\). A defect on a \(\Ctwo\) site can provide the degeneracy. Its two nearest \(\Cthreei\) neighbors, \(3.49\)~\AA{} away and \(5.28\)~\AA{} from each other, are interchanged by the twofold rotation of the site, which also maps their ordered moments onto each other~\cite{moon_magnetic_1968}, so they are degenerate if the defect and the surrounding order also preserve this symmetry. For such a pair, \(\mathbf{\hat{m}}_2-\mathbf{\hat{m}}_1\) has length \(1.63\) and lies perpendicular to the twofold axis, so a single pair orientation gives \(|\kappa|\leq1.63s_0\approx18~\mathrm{GHz/T}\), with \(\alpha=0\) at the maximum. The probed volume contains many grains (Methods), each with six symmetry-related pair orientations, so we use a bound that holds for all of them. The field enters equation~(\ref{eq:shifty}) only through the single-ion shifts \(-s_0(\mathbf{\hat{B}}\cdot\mathbf{\hat{m}}_i)B\), so the slope \(d\nu_\pm/dB\) of each line is a weighted average of the two single-ion slopes and is at most \(s_0\) in magnitude, for any orientation and field. The two components of equation~(\ref{eq:hyperbola}) of the main text therefore diverge with \(\kappa\le2s_0\). With \(g_\parallel^\mathrm{Z_1}=12.1\pm0.5\) from the ordered moment~\cite{moon_magnetic_1968} and \(g_\parallel^\mathrm{Y_1}\) unmeasured in \(\ErO\), \(s_0\) is uncertain by about \(25\%\), so \(2s_0=22\pm6~\mathrm{GHz/T}\). The component widths grow with field, from \(\approx0.45~\mathrm{GHz}\) FWHM at zero field to \(\approx0.75~\mathrm{GHz}\) at \(50~\mathrm{mT}\), so the fitted \(\kappa\) is an effective value.
\ssub{Coupling to a defect}{si:interactions-defect}
In the second picture, the \(\Erion\) ion couples to a Kramers defect, described as an effective spin \(\frac12\) with \(g\) tensor \(G\), which experiences a static field \(\mathbf{b}_\mathrm{Z_1}\) or \(\mathbf{b}_\mathrm{Y_1}\) with the \(\Erion\) in \(\mathrm{Z_1}\) or \(\mathrm{Y_1}\). Optical excitation of the \(\Erion\) ion changes the field at the defect, so transitions from a single initial defect level reach both defect levels of the excited configuration, and the doublet is set by the defect splitting there, \(h_\mathrm{Y_1}(B)=(\mu_B/h)|G(\mathbf{b}_\mathrm{Y_1}+B\mathbf{\hat B})|\). Equation~(\ref{eq:hyperbola}) of the main text then requires \((\mu_B/h)|G\mathbf{b}_\mathrm{Y_1}|\approx\delta\), \((\mu_B/h)|G\mathbf{\hat B}|\approx\kappa\), and \(G\mathbf{b}_\mathrm{Y_1}\perp G\mathbf{\hat B}\) for a minimum at zero field.

For dipolar coupling, a lattice sum over the magnetic structure of Ref.~\cite{moon_magnetic_1968} gives a field of \(111~\mathrm{mT}\) at a \(\Ctwo\) site, \(\mathbf{b}_\mathrm{Z_1}\), along its twofold axis. When one nearest \(\Cthreei\) neighbor is excited, its moment grows in proportion to \(g_\parallel\), so that
\begin{equation}
\mathbf{b}_\mathrm{Y_1}=\mathbf{b}_\mathrm{Z_1}+(\frac{g_\parallel^\mathrm{Y_1}}{g_\parallel^\mathrm{Z_1}}-1)\mathbf{b}_\mathrm{nb},
\end{equation}
where \(\mathbf{b}_\mathrm{nb}\), the field of that neighbor, is \((94,\pm58,\mp77)~\mathrm{mT}\) at \(3.49\)~\AA{} and  \((111,\pm91,\mp51)~\mathrm{mT}\) at \(3.98\)~\AA, in cube coordinates with the twofold axis along \(x\). Table~\ref{tab:kramer} applies these conditions to rare-earth Kramers ions, using their \(\Ctwo\)-site \(g\) tensors in \(\mathrm{Y_2O_3}\)~\cite{morrison_optical_1983}. No candidate reproduces the gap and \(\kappa\) together with dipolar fields alone. A spectator therefore requires additional interactions or modified local parameters, for example an exchange coupling that differs between \(\mathrm{Z_1}\) and \(\mathrm{Y_1}\). This conclusion is conditional on the host-derived \(g\) tensors and the undistorted lattice fields, and non-Kramers ions are outside its scope.

\begin{table}[!ht]
\caption{\textbf{Dipolar spectator model for Kramers ions on a $\boldsymbol{\Ctwo}$ site.} 
$g$ tensors and in-plane orientations are $\Ctwo$-site values in $\mathrm{Y_2O_3}$ from Ref.~\cite{morrison_optical_1983}, measured or calculated as marked. $g_{\perp,1}$ and $g_{\perp,2}$ are the largest and smallest values perpendicular to the twofold axis, $g_\parallel$ is the value along it, and $\phi_0$ is the direction of $g_{\perp,1}$, which we measure from the cube axis along which the nearest $\Cthreei$ neighbors are displaced. $h_\mathrm{Z_1}$ and $h_\mathrm{Y_1}$ are the zero-field defect splittings with all $\Erion$ ions in $\mathrm{Z_1}$ and with one nearest $\Cthreei$ neighbor in $\mathrm{Y_1}$, at $3.49$ or $3.98$~\AA. $\kappa_\mathrm{max}$ is the largest $\kappa$ compatible with a zero-field minimum when $h_\mathrm{Y_1}$ lies within $20\%$ of $\delta=0.44$~GHz, and ``none'' means it does not. Other alignments of the in-plane axes of Ref.~\cite{morrison_optical_1983} with the cube axes change $h_\mathrm{Y_1}$ but leave every $\kappa_\mathrm{max}$ below $12$~GHz/T. Measured for the $+53$~GHz satellite, $\kappa=21.2$~GHz/T.}
\label{tab:kramer}
\centering
\vspace{2pt}
\begin{tabular}{lcccccc}
\hline\hline
Ion & $(g_{\perp,1},\,g_{\perp,2},\,g_\parallel)$ & $\phi_0$ & & $h_\mathrm{Z_1}$ (GHz) & $h_\mathrm{Y_1}$ (GHz) & $\kappa_\mathrm{max}$ (GHz/T)\\ \hline
$\mathrm{Ce^{3+}}$ & $(2.938,\,0.819,\,0)$ & $29.7^\circ$ & meas. & 0.00 & 0.16, 0.32 & none\\
$\mathrm{Nd^{3+}}$ & $(4.395,\,0.433,\,1.648)$ & $45^\circ$ & meas. & 2.55 & 2.85, 2.91 & none\\
$\mathrm{Sm^{3+}}$ & $(0.713,\,0.428,\,0.312)$ & $-84.6^\circ$ & calc. & 0.48 & 0.55, 0.56 & none\\
$\mathrm{Gd^{3+}}$ & $(13.928,\,0.021,\,0.024)$ & $62.7^\circ$ & calc. & 0.04 & 1.09, 0.10 & none\\
$\mathrm{Dy^{3+}}$ & $(17.426,\,0.028,\,0.163)$ & $54.2^\circ$ & calc. & 0.25 & 0.97, 0.48 & 2.8\\
$\mathrm{Yb^{3+}}$ & $(5.95,\,2.00,\,1.58)$ & $-45^\circ$ & meas. & 2.45 & 2.93, 2.99 & none\\
\hline\hline
\end{tabular}
\end{table}

\ssub{Summary}{si:interactions-summary}
Within these assumptions, neither picture is reproduced by magnetic-dipole interactions alone. A pair requires electric-dipole or exchange-mediated transfer, and a spectator requires additional interactions or modified local parameters, for example an exchange coupling that differs between \(\mathrm{Z_1}\) and \(\mathrm{Y_1}\). We have not shown that either extension reproduces all observations. Orientation-resolved measurements on single crystals could distinguish the two pictures, since in the pair picture \(\kappa\) is fixed by the \(\Cthreei\) \(g\) tensor and the pair geometry.
\FloatBarrier

\end{document}